%% file: main_custom.tex
\documentclass[11pt, a4paper, twocolumn, headerbox]{everythingbagel}

\pdftrailerid{redacted}

\makeatletter
\renewcommand\bibentry[1]{\nocite{#1}{\frenchspacing\@nameuse{BR@r@#1\@extra@b@citeb}}}
\makeatother

\usepackage{inconsolata}
\usepackage{everythingbagel-colors}
\usepackage{placeins}
\usepackage{xurl} %

\newcommand{\datasetlink}[1]{\url{#1}}

\usepackage[authoryear, sort&compress, round]{natbib}

\headerlogo{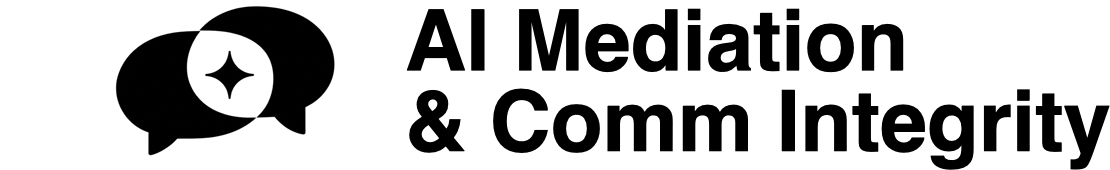}
\headerlogowidth{36mm}
\headerlogoposition{bottomright}

\title{\textit{Where Exactly Is the AI Text?} \\ A Fine-Grained Look at AI-Generated \\ Text on the Web}
\runningtitle{Where Exactly Is the AI Text? A Fine-Grained Look at AI-Generated Text on the Web}

\correspondingauthor{maty@stanford.edu}
\codeanddataurl{https://web.ai-mediation-lab.org}


\reportnumber{} %

\renewcommand{\today}{}

\author[1]{Maty Bohacek}
\author[2]{Jonas Dolezal}

\affil[1]{Stanford University}
\affil[2]{Imperial College London}

\begin{document}

\input{sec/0_abstract}

\maketitle

\input{sec/1_intro}
\input{sec/2_related_work}
\input{sec/3_data}

\input{sec/4_methods}
\input{sec/5_results}
\input{sec/6_discussion}
\input{sec/7_conclusion}

\input{sec/8_ai_usage}

\onecolumn
\bibliographystyle{abbrvnat}
\nobibliography*
\bibliography{refs}

\newpage
\appendix

\input{app/A_data}
\input{app/B_examples}
\input{app/C_topic_taxonomy}
\input{app/D_topic_categories}
\input{app/E_disclosure_regex}
\input{app/F_ad_providers}
\input{app/G_html_regions}
\input{app/H_detector_robustness}
\input{app/I_estimator}
\input{app/J_additional_results}

\end{document}

%% file: sec/0_abstract.tex
\begin{abstract}
Recent work has estimated that over a third of newly published pages on the open web contain AI-generated or AI-assisted text. These estimates, however, largely treat the web as a single population and lack the specificity to capture how this content differs across its many segments, e.g., \emph{where} it concentrates and \emph{how} it shapes the respective communities. Building on a corpus of representative samples of newly published content on the web from the Internet Archive's Wayback Machine, we present a detailed breakdown of AI text prevalence across top-level domains, topical categories, page regions, and ad monetization types. We first adapt an established correction method to allow for a more targeted and robust detection of AI-generated content on the web, and demonstrate its performance across a variety of configurations. We further introduce two new datasets, targeting Wikipedia and online news articles, that allow us to better examine these two segments. We find that the overall prevalence of AI on the internet masks substantial heterogeneity: AI text on the web is distributed unevenly across content categories, grows at different rates across top-level domains, and is rarely disclosed as AI-generated.
\end{abstract}

%% file: sec/1_intro.tex
\section{Introduction}

Since the onset of large language models (LLMs) in the fall of 2022, AI-generated text has become a major part of the open web. Recent web-scale studies estimate that, by mid-2025, over a third of newly published web pages contain AI-generated or AI-assisted text~\citep{dolezal2026impact, bestvater2026internet}, up from effectively zero before ChatGPT's release. These shifts have been tied to multiple downstream effects~\citep{dolezal2026impact}, including semantic contraction~\citep{agarwal2025ai, daryani2026homogenizing, zhang2025verbalized}, a positivity shift (potentially driven by sycophantic LLM outputs)~\citep{cheng2025social, malmqvist2025sycophancy, sharma2023towards}, and concerns about long-term degradation of data for future AI model training~\citep{alemohammad2023self, dohmatob2024strong, shumailov2024ai}.

Amid these disruptions, existing measurements of AI-generated text remain largely aggregate, with little attention to differences between the web's many segments, including \emph{where} this content concentrates and \emph{how} it shapes the respective communities. Prior web-scale analyses have studied the internet as a whole~\citep{dolezal2026impact, spennemann2025delving} or split it only coarsely, e.g., by generic top-level domain~\citep{bestvater2026internet}, while other work has focused on individual social media platforms~\citep{la2025machines, matatov2024examining, sun2025we} or newspapers~\citep{russell2025ai}, but none offer a fine-grained breakdown across segments of the web. This matters for several reasons. AI text is unlikely to be distributed uniformly, as both model maturity and adoption progressed at different rates across languages and content types, and the incentives and norms governing their use differ widely. Some segments, such as news and Wikipedia, also carry disproportionate epistemic weight, both in informing the public and in training future AI models. Finally, interventions such as disclosure requirements can only be effective once we know which segments are most affected.

In this paper, we close this gap with four contributions. (1) Building on a representative corpus of web pages sampled from the Internet Archive's Wayback Machine spanning 2022 to 2025~\citep{dolezal2026impact, garg2025longitudinal, wayback_machine}, we examine AI text prevalence along four axes: (a) top-level domains, (b) topical categories, (c) page regions and HTML elements, and (d) ad-monetization signals. (2) While existing estimates merely deploy pre-trained detectors of AI-generated content, they lack a calibration to the open web distribution. We hence adapt the Rogan-Gladen correction~\citep{rogan1978estimating,dolezal2026impact} to allow for such calibration as a two-component mixture estimator and show that since our assumptions are true for fully generated text but false for AI-assisted text, our estimates are more conservative lower bounds. (3) Additionally, we introduce two new datasets, targeting Wikipedia and online news articles. We collect and release these additional datasets because, despite their epistemic weight, the general web sample from \citet{dolezal2026impact} is too sparse in these segments to support reliable, statistically significant conclusions. (4) Finally, we examine whether any of this content is disclosed as AI-generated by its authors.

%% file: sec/2_related_work.tex
\section{Related Work}

\paragraph{Web-Scale Prevalence} The closest prior work by \citet{dolezal2026impact} constructed a corpus sampled from the Internet Archive's Wayback Machine and provided the first web-scale estimate of AI text prevalence. Using this data, they report an aggregate AI prevalence curve, along with breakdowns by page genre and topic, and test a set of hypotheses about impacts on online discourse. Our analyses pick up there.

\paragraph{Platform- and Genre-Specific Prevalence} Other studies have characterized the population of AI-generated content on specific platforms or in specific genres: scientific writing and peer review~\citep{kobak2025delving, liang2024monitoring}, news~\citep{russell2025ai}, social media~\citep{la2025machines, matatov2024examining, sun2025we}, translation~\citep{thompson2024shocking}, and coding~\citep{daniotti2026using}. By construction, these studies do not speak to the relative prevalence of AI text across segments of the web over time.

\paragraph{Properties and Effects of AI Text} Further work has described the qualitative properties of AI-generated text---e.g., semantic homogenization~\citep{agarwal2025ai, daryani2026homogenizing}, sycophancy~\citep{malmqvist2025sycophancy, sharma2023towards}, and hallucination~\citep{huang2025survey}---and the concerns these properties raise for online discourse~\citep{ferrara2026generative, muzumdar2025dead, santy2025incentives, tan2025AISlop}. Our results complement this work by localizing where the AI-generated content driving these dynamics lives.

\paragraph{Detectors and Prevalence Estimation} Several studies have proposed, benchmarked, or stress-tested AI-generated text detectors~\citep{basani2025diversity, dugan2024raid, fraser2025detecting, hans2024spotting, sadasivan2025can, wu2025survey}. We adopt a detector benchmarked in \citet{dolezal2026impact}, which compared detectors on controlled test texts and validated them on the same Internet Archive corpus. This literature evaluates detectors as classifiers for the task of document-level classification, which informs the construction of respective benchmarks. Here, we are concerned with population-level inference.\footnote{Importantly, a weaker document-level classifier can still be used to produce an accurate population-level estimate, provided its behavior on human text is well understood, and conversely, a strong document-level classifier may lead to an inaccurate population-level estimate, as established by \citet{hopkins2010nonparametric} and \citet{forman2008quantifying}.}

%% file: sec/3_data.tex
\section{Data}

\subsection{Generic Web}

Our first data source is the corpus released by \citet{dolezal2026impact}, spanning approximately $21{,}000$ web pages, sampled from the Internet Archive's Wayback Machine across $36$ monthly intervals between June 2022 and May 2025. The sample uses the longitudinal scheme of \citet{garg2025longitudinal}, stratifying on time of first archival, MIME type, URL depth, and top-level domain to approximate a uniform draw from publicly accessible web pages. As a result, the corpus approximates a representative sample of newly published pages to the open web on a monthly basis. Visible page text is extracted via Trafilatura~\citep{barbaresi2021trafilatura} and each page is assigned a score from an AI text detector.

The construction of the sample relies on the Internet Archive's CDX index. Due to its known limitations, namely a pull toward heavily archived domains and inconsistent yearly proportions, as both the web and the Internet Archive's crawling capacity grow simultaneously, two corrections are applied: earlier years are upsampled by extracting top-level URLs from deep links, and heavily archived domains are downsampled on a logarithmic scale. For each sampled URL, the oldest available snapshot is retrieved in the form of HTML. Only English pages whose longest paragraph is at least $100$ words long are kept. This is achieved by first extracting only the visible text from the page, stripping menus, headers, footers, and similar elements using Trafilatura, keeping the longest paragraph as the page's text sample, and then detecting the language with \texttt{langdetect}~\citep{danilak2014langdetect}. The generic web corpus, like the two we introduce below, is English only.

A page can end up in the Archive through one of two routes. Either it is crawled directly by the Internet Archive, whose crawlers discover and revisit pages by following links from pages already fetched, or it is submitted by users through the Save Page Now feature~\citep{graham2019spn}. Both of these approaches favor well-known, densely linked domains, which is what the downsampling above offsets. Sites that block crawlers or serve them altered content nonetheless remain under-represented, so the sample should be understood as representative of newly published content to the web, in the sense established by \citet{garg2025longitudinal} and adopted by \citet{dolezal2026impact}. Examples of representative documents are shown in Appendix~\ref{app:examples_web}.

This corpus is well suited to statements about the generic web, but its stratified-uniform design means that two segments of the web we are particularly interested in---Wikipedia and online news---are too sparsely represented to support fine-grained conclusions on their own. To examine AI text prevalence in these two segments, we collect and release two additional, purpose-built datasets, described next. All three corpora consist only of publicly published text and its metadata; we collect no personally identifying information beyond what appears in the published text itself.

\subsection{English Wikipedia Articles}

To obtain a representative sample of newly created English Wikipedia articles (excluding redirects) at their first revision, we query Wikimedia's PAWS~\citep{wikimedia_paws} in August-September 2025. For each day between June 2022 and July 2025, we collect all main-namespace pages whose first revision, identified by its minimum revision ID, falls on that day, up to a never-reached cap of $1{,}000$ per day. Redirects are excluded. In Appendix~\ref{app:wiki_coverage}, we compare the sample with Wikimedia's reported statistics on new articles and discuss the effects of our filters and of deletions before our query.
 
Each article's raw text is retrieved from the MediaWiki Action API~\citep{mediawiki_api} and converted to plain text by removing markup and formatting elements. The resulting text is broken into passages of up to $500$ words; passages below $50$ words are discarded. Each passage is scored as a separate document; weighting articles equally instead changes the 2025 estimate by $-2.3$ percentage points (Appendix~\ref{app:passage_weighting}).

This leaves us with a total of $238{,}428$ Wikipedia articles, with mean length of $1{,}711$ characters. The dataset is available at \datasetlink{https://huggingface.co/datasets/ai-mediation/where-is-ai_wiki} under the CC BY-SA 4.0 license of the underlying Wikipedia text. Additional statistics and representative examples are included in Appendices~\ref{app:data_wiki} and~\ref{app:examples_wiki}.

\subsection{English News Articles}

To obtain a representative sample of newly published online news articles, we use the Wayback Machine News Archive API~\citep{wayback_machine_news}, which indexes content from online news outlets. For each day between August 1, 2022 and September 14, 2025, we iterate through all result pages to retrieve the full set of articles. The API returns approximately $110{,}000$ candidate articles per day, of which we randomly sample $10{,}000$.

We retain only English-language articles, as indicated by the API metadata, and use the article snippet returned by the API as the text sample. Texts shorter than $100$ words are discarded.

This leaves us with a total of $994{,}919$ news articles, with mean length of $2{,}351$ characters. The dataset is available at \datasetlink{https://huggingface.co/datasets/ai-mediation/where-is-ai_news}, with the metadata and annotations we add released under the same CC BY-SA 4.0 license. The article text remains the property of its publishers and is shared for non-commercial research purposes only. Additional statistics and representative examples are included in Appendices~\ref{app:data_news} and~\ref{app:examples_news}.

\input{fig/wiki_news}

\input{fig/topic_curated}

%% file: fig/wiki_news.tex
\begin{figure*}[t]
    \centering
    \includegraphics[width=\linewidth]{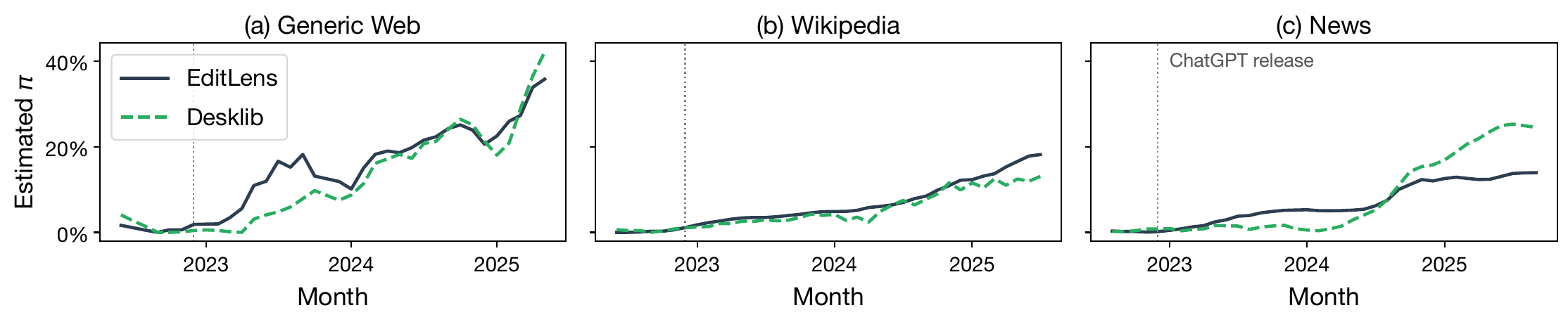}
    \caption{\textbf{AI-generated English text across (a) the generic web, (b) Wikipedia, and (c) news.} Monthly estimated prevalence $\hat{\pi}$ of AI-generated or AI-assisted text, a lower bound on the true share, under EditLens (solid) and Desklib (dashed), with a separate pre-ChatGPT baseline for each corpus and detector. See the \emph{Overall AI Prevalence} paragraphs in Results for how each series is constructed.}
    \label{fig:wiki_news}
\end{figure*}

%% file: fig/topic_curated.tex
\begin{figure*}[t]
    \centering
    \includegraphics[width=\linewidth]{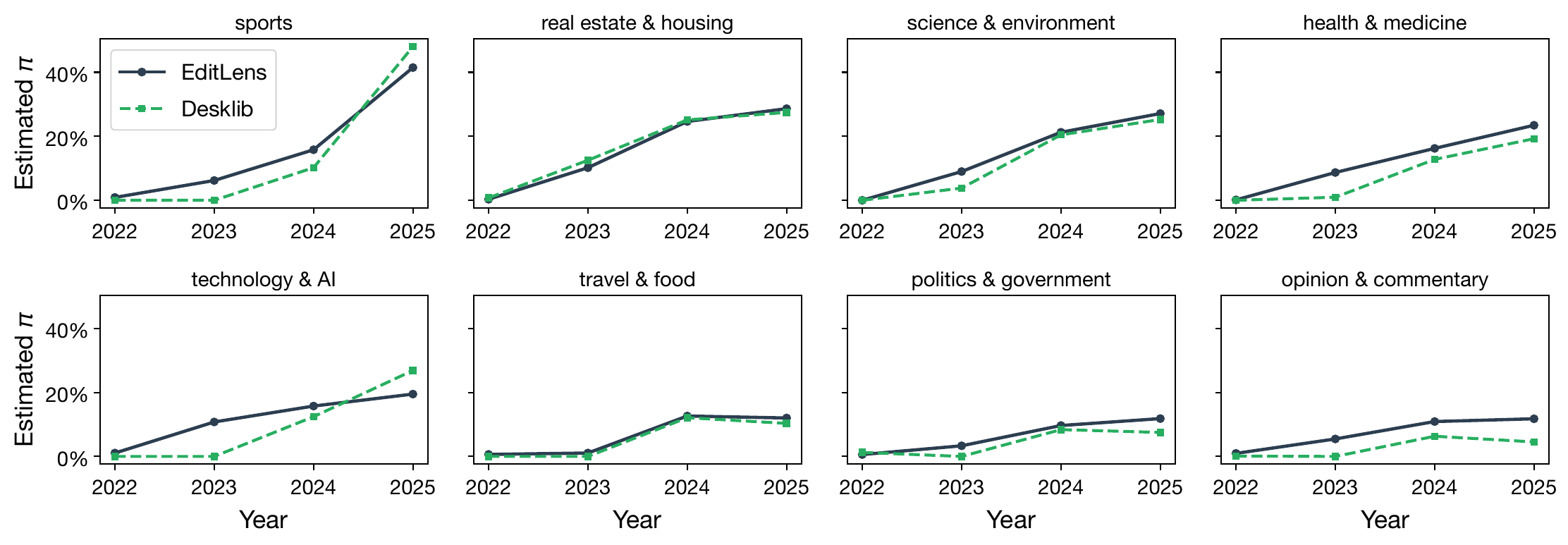}
    \caption*{(a) Estimated prevalence by topic on the generic web}
    \vspace{0.6em}
    \begin{minipage}[t]{0.48\linewidth}
        \centering
        \fbox{\includegraphics[width=\dimexpr\linewidth-2\fboxsep-2\fboxrule\relax,height=0.18\textheight,keepaspectratio]{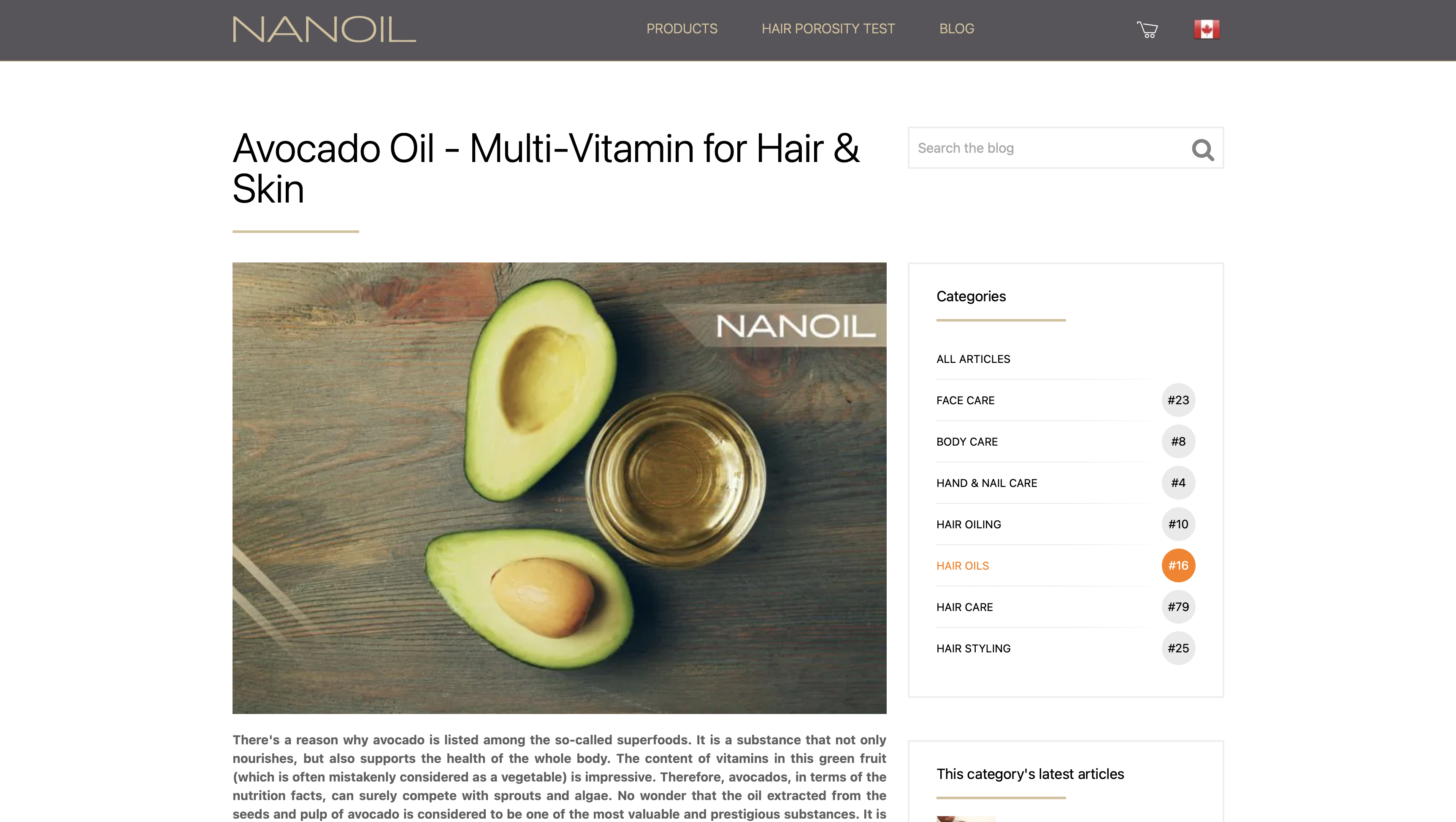}}
        \vspace{0.2em}
        \caption*{(b) Page predicted as not AI-generated (Desklib score 0.01)}
    \end{minipage}
    \hfill
    \begin{minipage}[t]{0.48\linewidth}
        \centering
        \fbox{\includegraphics[width=\dimexpr\linewidth-2\fboxsep-2\fboxrule\relax,height=0.18\textheight,keepaspectratio]{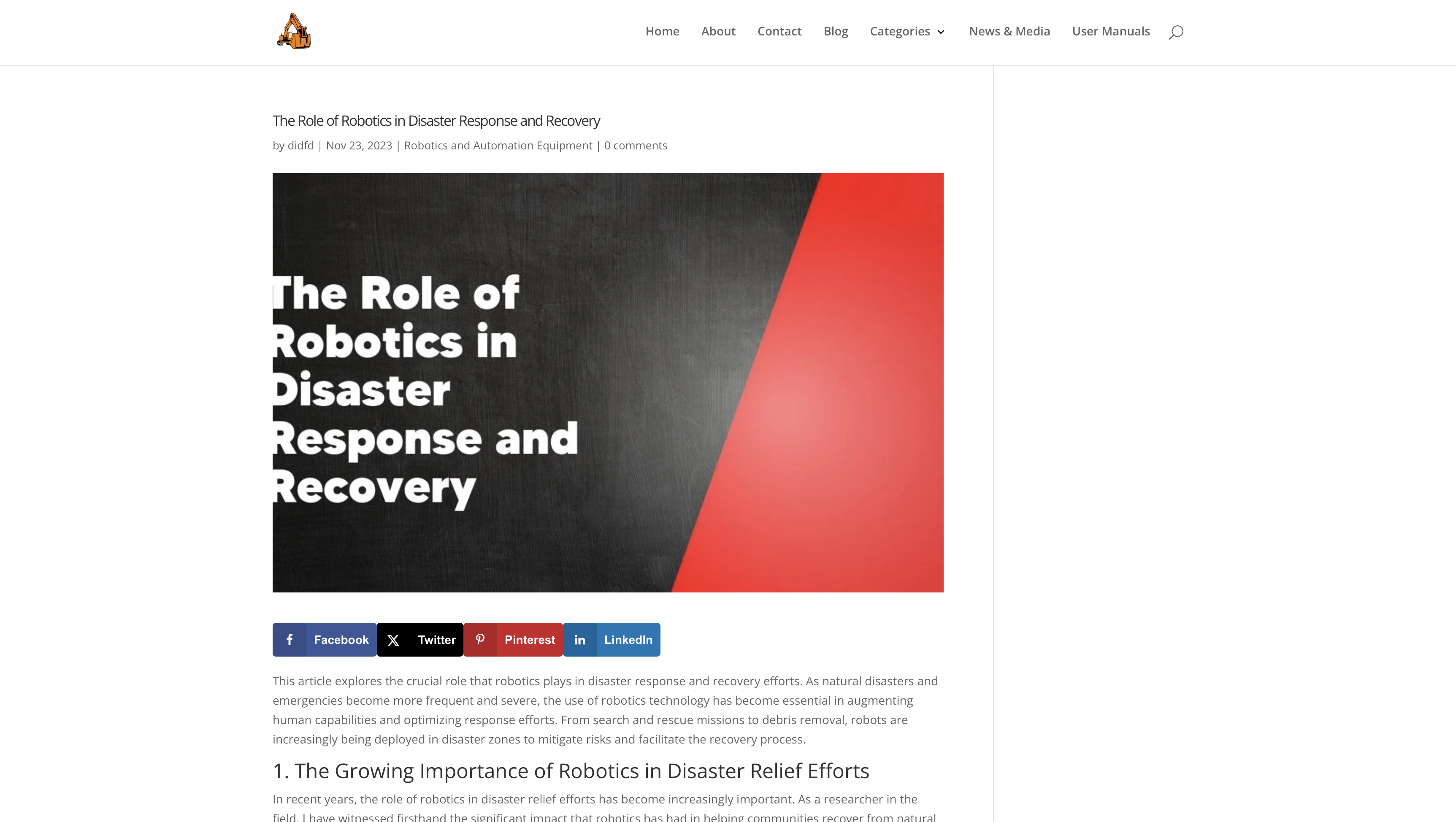}}
        \vspace{0.2em}
        \caption*{(c) Page predicted as AI-generated (Desklib score 1.00)}
    \end{minipage}
    \caption{\textbf{Estimated prevalence of AI-generated text by topic on the generic web, with example pages.} (a) Yearly estimated prevalence $\hat{\pi}$ under EditLens (solid) and Desklib (dashed) for the eight topics with the highest 2025 values. (b-c) Two example pages from the generic web; their extracted text and detector predictions are included in Appendix~\ref{app:examples_web}. All $12$ topics are shown in Appendix~\ref{app:full_topic}.}
    \label{fig:topic_curated}
\end{figure*}

%% file: sec/4_methods.tex
\section{Methods}

\subsection{Estimating AI Prevalence}
\label{sec:estimator}

\paragraph{Setup} A detector assigns each document a raw score $s \in [0, 1]$, with higher values indicating that the text is more likely AI-generated. Our quantity of interest is the prevalence $\pi(t)$, the fraction of AI-generated or AI-assisted text in a subset of documents (e.g., a corpus, topic, or TLD) at time $t$. Raw scores are not calibrated, so neither a single score nor the mean score of a subset can be understood as prevalence directly; an estimator is needed to map one to the other.

\paragraph{Mixture Model} Within a subset, the detector assigns mean score $\mu_H$ to human text and $\mu_A$ to AI text. The observed mean at time $t$ is then a mixture of the two, $E[s \mid t] = \pi(t)\,\mu_A + (1-\pi(t))\,\mu_H$, which rearranges to
\[
\pi(t) \;=\; \frac{E[s \mid t] - \mu_H}{\mu_A - \mu_H}.
\]
Using this estimator requires values for $\mu_H$ and $\mu_A$, both of which can be measured.

\paragraph{Baseline Period} $\mu_H$ is measured on a baseline period, a time window in which it can reasonably be asserted that $\pi = 0$, i.e., that the subset contains little to no AI-generated text. Since human writing itself changes over time, this window should be as recent as possible. We denote the mean raw score over the baseline period by $b$, which serves as our measurement of $\mu_H$. In our case, the baseline period covers all data before ChatGPT's release on November 30, 2022, and $b$ is computed separately for each subset; where a subset holds fewer than ten documents in that window, the corpus-wide baseline is substituted.

\paragraph{Estimated Prevalence} Measuring $\mu_A$ is more involved, due to the temporal development of models and the intensity with which they are applied to any given text. The normalization in common use avoids the question by setting $\mu_A = 1$, which assumes a detector scores AI text at the very top of its range. This normalization is often presented as a mere ad hoc correction, while it is in fact the estimator above, equivalent to the Rogan-Gladen correction~\citep{rogan1978estimating} used by \citet{dolezal2026impact} when applied to mean scores. We report this form as the estimated prevalence, with $\bar{s}$ the mean raw score of a subset in a given time period,
\[
\hat{\pi} = \mathrm{clip}\!\left(\frac{\bar{s} - b}{1 - b},\; 0,\; 1\right).
\]
As $\bar{s}$ never exceeds $1$, the clipping only affects periods whose mean score falls below the baseline, setting $\hat{\pi}$ to zero. Since detectors do not score AI text at their ceiling in practice, $\hat{\pi}$ is a lower bound on $\pi$ by a factor of $(1-\mu_H)/(\mu_A-\mu_H)$. Because this factor differs between subsets, $\hat{\pi}$ is comparable within a subset over time, not across subsets. We measure $\mu_A$ directly below.

\subsection{Implementation Details}
\label{sec:imp_deets}

\paragraph{Detectors} We score each document with the Desklib detector~\citep{desklib2025aitextdetector}, which produces a score bounded within $[0, 1]$. We choose Desklib on the basis of the benchmark of \citet{dolezal2026impact}, conducted specifically for web-scale AI text detection, which tested detectors on controlled texts of varying length, model family, and model version and validated them on this same corpus. Desklib matched the commercial Pangram 3 API~\citep{pangram_api_docs} on text length and model family and exceeded it across model versions, while remaining open and reproducible at the scale we require. The same benchmark found it weaker on HTML-embedded and non-English text, of which the second does not apply here and the first we return to when interpreting the page-structure results. We complement it with EditLens~\citep{thai2025editlens}, the open-weight release from Pangram, whose commercial v3 API was the strongest performer in that benchmark. EditLens rates the degree of AI involvement on a four-point scale, and we treat any non-zero rating as AI involvement, so that its raw score is binary. We compute $\hat{\pi}$ separately for each detector.

\paragraph{Validation} Separately from its inputs, the mixture model makes two predictions that feed into none of our estimates and can therefore be used to check it: two detectors applied to the same subset must return the same $\pi$, and on held-out human text the estimator must return zero. We test both below, along with recovery on synthetically constructed mixtures with known proportions of AI involvement. We further validate our setup on two tailored datasets. First, text captured before ChatGPT's release can be reasonably expected to be human-written, so whatever a detector assigns to it measures whether $\hat{\pi}$ carries a spurious floor (i.e., how far above zero it sits when no AI text is present). The second is a random sample of $1{,}000$ Wikipedia passages and $1{,}000$ news articles from across the full window, which we score with Pangram's commercial API~\citep{pangram_api_docs} and use to calibrate the EditLens model we run on the full corpora (Appendix~\ref{app:calibration}). The two detectors have distinct architectures and training regimes (Desklib is based on DeBERTa-v3 and EditLens on Llama-3.2-3B).

\subsection{Topic Categorization}
\label{sec:topics}

We assign one of \textbf{12} topic categories to each document (e.g., \textit{sports}, \textit{technology \& AI}, \textit{health \& medicine}, \textit{travel \& food}). The full category list is given in Appendix~\ref{app:topics}. The categories are derived from IPTC Media Topics~\citep{iptc_mediatopics}, following steps described in detail in Appendix~\ref{app:taxonomy}.\footnote{\textit{Opinion \& commentary} is retained despite being a genre, because it is a large and distinctive share of web text of particular interest in the context of AI use.}

We assign topics by embedding similarity: each document's text and each category's seed description are embedded with \texttt{bge-base-en-v1.5}~\citep{xiao2024cpack}, and each document is assigned to the category whose representation is most similar in terms of cosine similarity. The seed descriptions play the role that keywords play in keyword-based retrieval, where findings are often biased by the choice of keywords (Appendix~\ref{app:keywords}). We take two steps to mitigate this bias. First, seed descriptions are taken from the IPTC definitions. Second, each seed is replaced by the mean embedding of the $K$ documents nearest to it ($K = 3{,}000$ for Wikipedia and news, and $500$ for the smaller generic-web corpus), after which each category's representation is recomputed over five iterations from the documents assigned to it with a similarity of at least $0.70$, so that the final representation of a category is calibrated to the measured distribution instead of being asserted. We assess the stability of this assignment in Appendix~\ref{app:topic_validation} and treat the topic breakdown as exploratory.

\subsection{AI Disclosures}

We check each document's text for self-disclosures of AI authorship or usage using 11 case-insensitive regex patterns (see Appendix~\ref{app:ai_disclosure_patterns}). All matches were then manually reviewed to distinguish genuine disclosures from incidental mentions of AI, which the small number of matches made feasible. To estimate what the patterns miss, we also ask an LLM judge (Claude Opus 5.5) whether each of $1{,}000$ randomly sampled documents per corpus discloses AI authorship or assistance (Appendix~\ref{app:disclosure_judge}). On Wikipedia, where editors typically disclose AI use in edit summaries or on talk pages, we additionally check the revision history, talk page, and deletion log of $1{,}560$ articles (Appendix~\ref{app:wiki_history}).

\subsection{Ads and Monetization}

For the generic-web corpus, the only domain for which we have the original HTML and not merely the extracted text, we detect the presence and density of prominent ad-network and tracker scripts (e.g., Google Tag Manager, Google AdSense, Taboola, Outbrain). Specifically, each page is compared with a list of $29$ ad-network and tracker provider string patterns (Appendix~\ref{app:ad_providers}). Based on these matches, we derive the following values for each page: \textit{has ads} (binary flag), \textit{distinct providers} (integer), and \textit{ad density} (float). The last variable, defined as total ad-keyword matches per $1{,}000$ visible words, is used as a primary measure.

\subsection{HTML Structure}

To analyze where on the page text appears, we align the visible text of each generic-web page back to its archived HTML and record its structural location and enclosing HTML tag. The unit of analysis here is a fixed-length text chunk; for each page, we split Trafilatura-extracted text~\citep{barbaresi2021trafilatura} into non-overlapping 25-word windows (up to 40 per page) and match each chunk to the DOM element whose visible text contains it. Each element is assigned to one of five structural regions: \textit{main content}, \textit{header or nav}, \textit{sidebar}, \textit{footer}, or \textit{comments}, using simple heuristics over common HTML tag patterns (Appendix~\ref{app:html_regions}). Elements matching no known pattern are labeled \textit{unknown}. We additionally record the enclosing HTML tag for each matched chunk (e.g., \texttt{<article>}, \texttt{<p>}, \texttt{<div>}, \texttt{<td>}, \texttt{<li>}) and define a page's \textit{dominant tag} as the plurality tag across all matched chunks. BeautifulSoup~\citep{richardson2007beautifulsoup} is used to re-parse archived HTML files.

%% file: sec/5_results.tex
\section{Results}

\subsection{Detector Behavior}
\label{sec:res_validation}

\begin{figure*}[t]
    \centering
    \includegraphics[width=\linewidth]{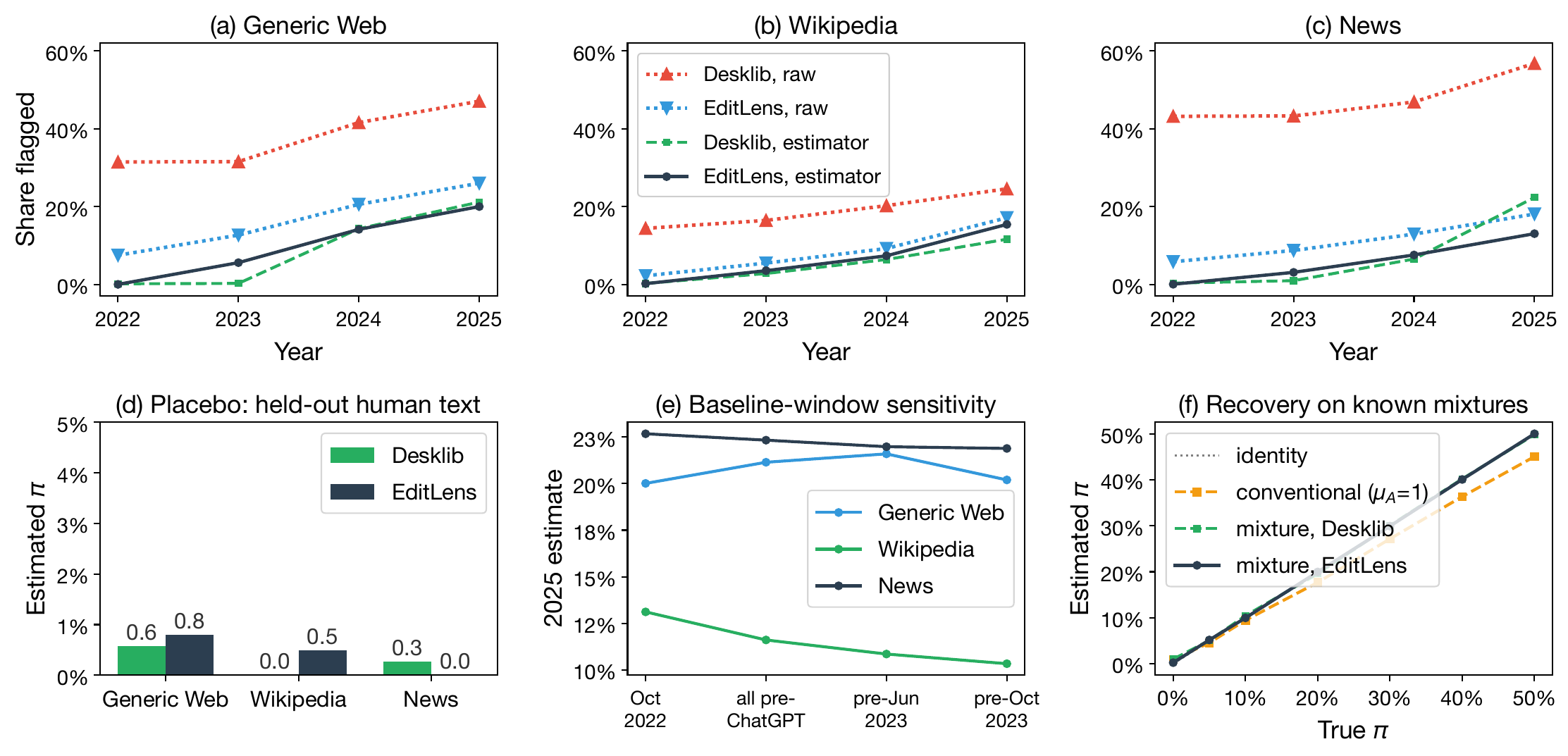}
    \caption{\textbf{Detector behavior and method validation.} (a-c) Raw flag rates and estimated prevalence $\hat{\pi}$ (``estimator'') for both detectors across the three corpora. (d) The estimator returns approximately zero on held-out human text. (e) The 2025 estimate is insensitive to the choice of baseline window. (f) On mixtures of known composition, the estimator with measured $\mu_A$ (``mixture'') recovers the true proportion, while $\hat{\pi}$, which assumes $\mu_A=1$ (``conventional''), understates it.}
    \label{fig:validation}
\end{figure*}

We first describe the behavior of raw detector scores. Text published before ChatGPT's release can reasonably be expected to be human-written, and so any such document a detector flags is most likely a false positive. Desklib flags a large share of this text: on the generic web, $31.4\%$ of pre-ChatGPT pages score above $0.5$ and $13.0\%$ above $0.9$ ($n=3{,}855$; Figure~\ref{fig:validation}a), on Wikipedia $14.2\%$ and $3.6\%$ ($n=41{,}584$; Figure~\ref{fig:validation}b), and in news $42.9\%$ and $19.5\%$ ($n=108{,}939$; Figure~\ref{fig:validation}c). EditLens has a lower floor, flagging $7.5\%$, $0.7\%$, and $3.7\%$ of pre-ChatGPT documents in the three corpora, respectively. One potential explanation for this is that much of human writing on the web is formulaic, which is a quality often used to characterize AI-generated text. In practice, raw flag rates overstate prevalence by an amount that differs between detectors and corpora. This floor is what the estimator described next has to remove.

\subsection{Estimator Validation}
\label{sec:method_validation}

We then test whether the estimator removes this floor and behaves as the mixture model predicts (Appendix~\ref{app:estimator}). First, on pre-ChatGPT text, $\hat{\pi}$ is $0.0\%$ in all three corpora under both detectors (Figure~\ref{fig:validation}a-c). Second, when $\mu_H$ is fit on one half of the pre-ChatGPT window and $\hat{\pi}$ is computed on the other, it returns at most $0.8\%$, where the true value is expected to be zero (Figure~\ref{fig:validation}d). Third, varying the baseline window across four definitions moves the 2025 estimate by at most $2.8$ percentage points and leaves the ordering of the corpora unchanged (Figure~\ref{fig:validation}e). Fourth, although the two detectors have very different raw floors, their estimates differ by only $2.1$ percentage points on average across the twelve corpus-year cells (Figure~\ref{fig:validation}a-c). The only substantial exception is news in 2025, where Desklib gives $22.3\%$ and EditLens $13.0\%$ (Figure~\ref{fig:validation}c), which also reverses the ordering of news and Wikipedia between the two detectors.

Finally, to test recovery where $\pi$ is not zero, we produce three conditions of AI involvement from pre-ChatGPT passages (polished, reworded, and written from scratch) and measure $\mu_A$ for each (Appendix~\ref{app:estimator}). Both detectors score fully generated text at $\mu_A = 1.000$ in all three corpora. Desklib scores reworded passages lower, at $\mu_A = 0.988$ on the web, $0.838$ on Wikipedia, and $0.946$ in news, compared with human baselines of $\mu_H = 0.335$, $0.102$, and $0.390$, respectively. When we mix these reworded passages into human text at known proportions, the estimator with measured $\mu_A$ recovers the true share, while $\hat{\pi}$, which assumes $\mu_A = 1$, underestimates it (Figure~\ref{fig:validation}f), most of all on Wikipedia, where it returns $0.41$ for a true share of $0.5$ (Figure~\ref{fig:synth_recovery}). All estimates we report should hence be understood as conservative lower bounds.

\subsection{Generic Web}

\begin{figure}[t]
    \centering
    \includegraphics[width=\linewidth]{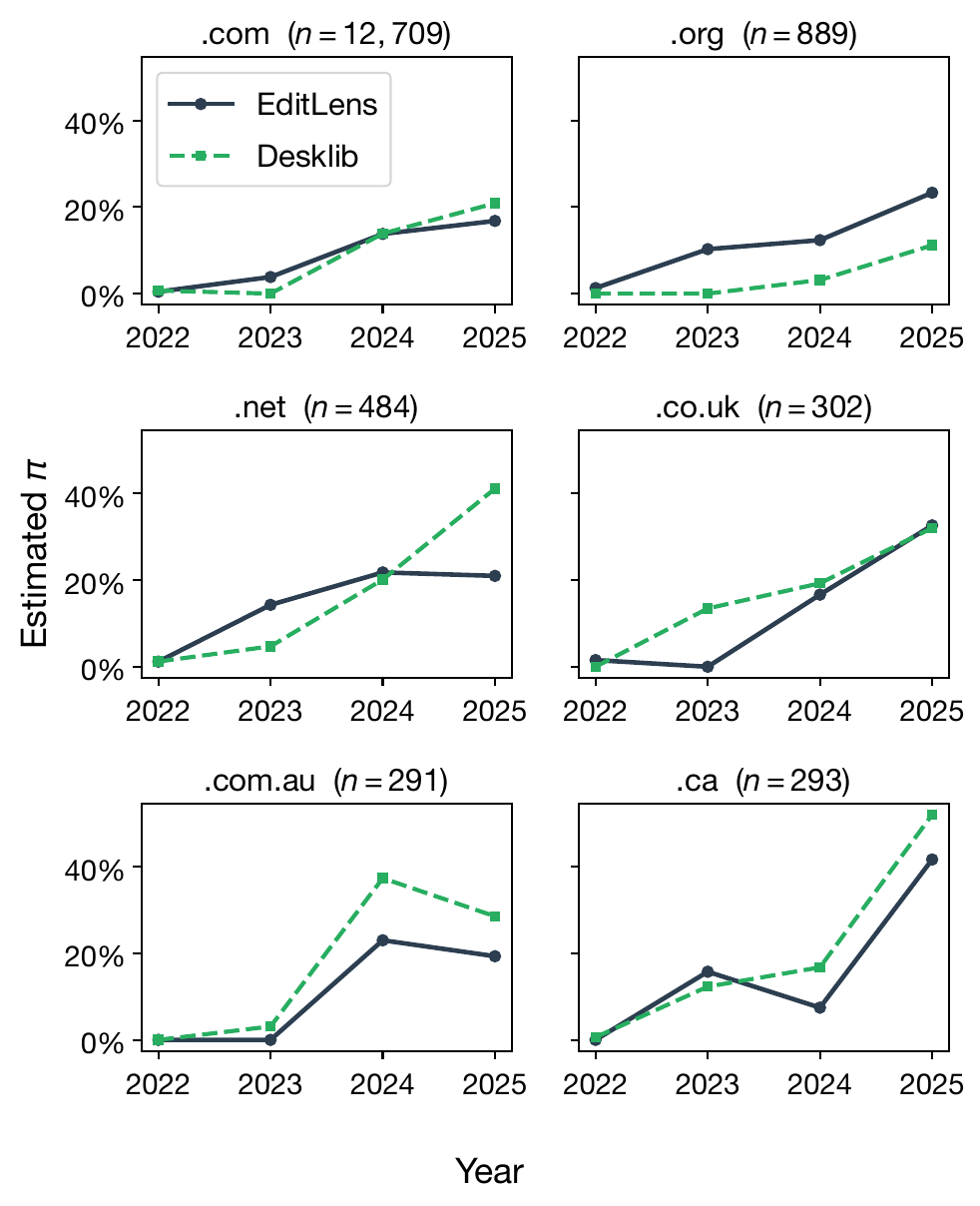}
    \caption{\textbf{Estimated prevalence of AI-generated text by top-level domain, 2022-2025.} Yearly $\hat{\pi}$ under EditLens (solid) and Desklib (dashed), with a separate baseline for each TLD. \texttt{.ca} and \texttt{.co.uk} rise steeply under both detectors, while \texttt{.com} grows more moderately. See Appendix~\ref{app:full_tld} for further TLDs.}
    \label{fig:tld_curated}
\end{figure}

\paragraph{Overall AI Prevalence}

Figure~\ref{fig:wiki_news}a shows the monthly estimated prevalence on the generic web, restricted to recently published pages (i.e., those published within $12$ months before their first capture~\citep{dolezal2026impact}). In 2025, $\hat{\pi}$ reaches $28.2\%$ under EditLens and $29.3\%$ under Desklib, and so the two detectors agree closely ($\Delta = 1.1$\,pp). Across all pages, regardless of publication date, the 2025 estimate is lower, at $21.1\%$ under Desklib (Figure~\ref{fig:validation}a).

\paragraph{Top-Level Domains}

We next break down AI text prevalence by top-level domain (TLD). Figure~\ref{fig:tld_curated} shows the year-over-year estimated prevalence for a curated set of high-volume TLDs. \texttt{.ca} and \texttt{.co.uk} grow most steeply, rising from near zero in 2022 to $41.7\%$ and $32.7\%$ in 2025 under EditLens, and to $52.0\%$ and $32.1\%$ under Desklib, respectively, while \texttt{.com} grows more moderately (to $16.8\%$ and $20.9\%$ in 2025). These divergences occur even between TLDs with similar linguistic and regulatory contexts. AI deployment patterns, hence, appear to be shaped by content and operators that cluster on each TLD, in addition to language and geography. An extended TLD breakdown for $12$ high-volume TLDs is given in Appendix~\ref{app:full_tld}.

\paragraph{Topics}

A parallel breakdown by topical category reveals an even sharper concentration. Figure~\ref{fig:topic_curated} shows year-over-year estimated prevalence for a curated set of topics, each with its own baseline $b$ (Appendix~\ref{app:topic_fpr}).

The two detectors largely agree, especially for the top categories: \textit{sports} at $41.5\%$ under EditLens and $48.0\%$ under Desklib by 2025, followed by \textit{real estate \& housing} ($28.6\%$, $27.5\%$) and \textit{science \& environment} ($27.1\%$, $25.2\%$). They agree less on others, e.g., \textit{entertainment \& culture} ($8.5\%$, $19.4\%$) and \textit{economy \& business} ($11.5\%$, $19.5\%$). All topics are shown in Appendix~\ref{app:full_topic}.

\paragraph{HTML Structure}

To understand differences in localization of AI text within the page, we score each chunk by the structural region of the page it occupies. As reported in Table~\ref{tab:html_region}, \textit{main content} is flagged as AI-generated or AI-assisted at $6.2\%$ ($n=940$), compared with $4.7\%$ for \textit{header or nav} ($n=148$), and $4.6\%$ for \textit{sidebar} ($n=367$).

\paragraph{Ads and Monetization}

We find a modest relationship between AI text and ad monetization. Pages with a high raw Desklib score ($>0.9$, $n=398$) contain ads at a rate of $64.6\%$, compared with $56.0\%$ for low-scoring ones ($<0.2$, $n=844$; Fisher $p = 0.0045$, odds ratio $1.43$). The higher ad rate appears only at the very high end of the raw score ($56.0\%$ at $\leq 0.2$, $50.2\%$ at $0.2$-$0.4$, $54.8\%$ at $0.4$-$0.6$, $56.4\%$ at $0.6$-$0.8$, and $64.0\%$ at $\geq 0.8$). Correlations between the Desklib score and ad features are similarly small but positive and significant (Pearson $r \approx 0.06$-$0.07$ for provider count, ad presence, and ad density; all $p < 0.05$, $n = 1{,}786$).

\paragraph{AI Disclosures}

We also examine whether any of the examined content is explicitly disclosed as AI-generated or AI-assisted. Only ten pages in the whole dataset matched at least one regex pattern. Manual inspection showed that nine of these were incidental mentions of AI (including instructional content about ChatGPT, reporting on the G7 AI Code of Conduct, references to AI-generated images, and affiliate-link boilerplate). Only one page contained a genuine disclosure: a page on \texttt{re-how.net} with the footer notice, \textit{``this article has been partially generated with the assistance of AI.''} The LLM judge finds no further disclosures among $1{,}000$ sampled pages (Appendix~\ref{app:disclosure_judge}). This is consistent with concurrent findings in newspaper-focused work~\citep{russell2025ai}, but, to our knowledge, ours is the first to establish it at the level of a representative web sample.

\subsection{English Wikipedia Articles}

\paragraph{Overall AI Prevalence}

Figure~\ref{fig:wiki_news}b shows the monthly estimated prevalence for newly created English Wikipedia articles. The curve stays near the pre-ChatGPT baseline through 2023 and rises only gradually thereafter, reaching roughly $14\%$ under Desklib and $18\%$ under EditLens by mid-2025. Averaged over 2025, $\hat{\pi}$ is $15.4\%$ under EditLens and $11.6\%$ under Desklib ($\Delta = 3.8$\,pp).

\paragraph{Topics}

Breaking the Wikipedia sample down by topic shows a milder concentration than on the open web. Under per-topic baselines, the largest 2025 values are \textit{science \& environment} ($26.1\%$), \textit{health \& medicine} ($24.6\%$), and \textit{travel \& food} ($20.2\%$). \textit{Sports} comes out at $0.5\%$ under its own baseline and at $19.4\%$ under the corpus baseline. We attribute this to sports stubs (e.g., roster tables, fixture lists, season summaries) being among the most formulaic articles on Wikipedia. The per-topic baseline removes their $19.0\%$ pre-ChatGPT floor, which accounts for essentially all of the apparent AI content in the category. The remaining topics fall between $8\%$ and $15\%$.

\paragraph{Survivorship and Subsequent Edits}

\begin{figure*}[t]
    \centering
    \includegraphics[width=\linewidth]{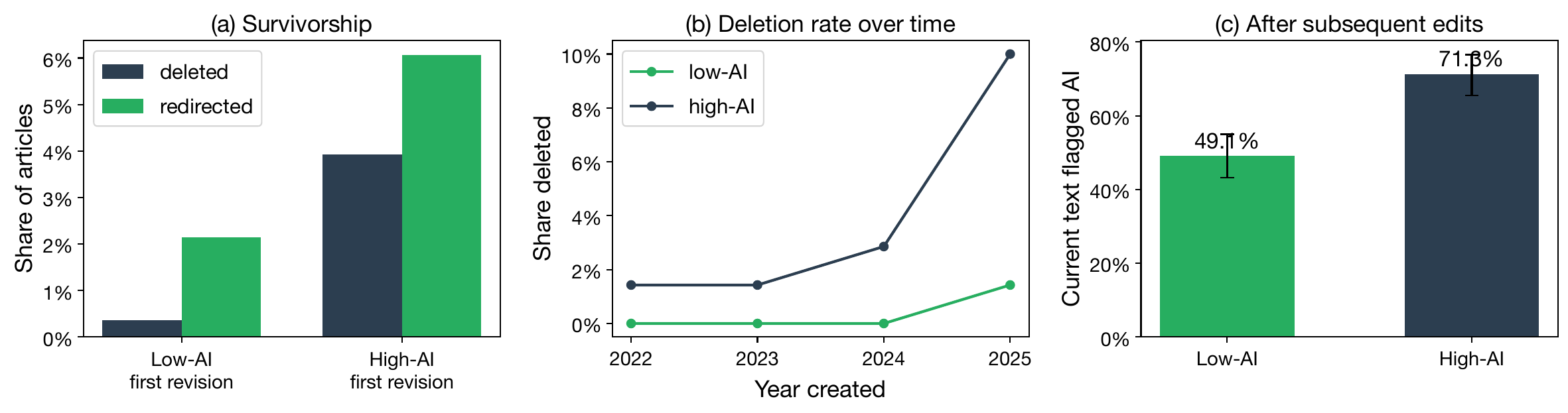}
    \caption{\textbf{Wikipedia survivorship and edit trajectory.} (a) Deletion and redirection rates by first-revision AI score band. (b) Deletion rate by year of creation. (c) Share of surviving articles whose current text is still flagged as AI after subsequent edits.}
    \label{fig:wiki_trajectory}
\end{figure*}

Sampling at first revision may be misleading, since many Wikipedia articles do not survive or undergo substantial changes. We therefore tracked a stratified sample of $560$ articles---$70$ articles per year whose first revision has a mean Desklib score above $0.9$ (likely AI-generated) and $70$ with a score below $0.2$ (likely human-written)---from first revision to their current state. High-scoring first revisions were deleted in $3.9\%$ and redirected in $6.1\%$ of cases, while low-scoring ones were deleted in only $0.4\%$ and redirected in $2.1\%$ (Figure~\ref{fig:wiki_trajectory}a). The gap in deletions is largest for articles created in 2025, where $10.0\%$ of high-scoring and $1.4\%$ of low-scoring articles were deleted (Figure~\ref{fig:wiki_trajectory}b). The attrition is not complete, though, and most high-scoring articles remain published. Among the $524$ survivors, $71.3\%$ of high-scoring articles are still flagged as such today, while this only applies to $49.1\%$ of those that began low (Figure~\ref{fig:wiki_trajectory}c). This means that most articles flagged as AI-written at creation remain flagged after subsequent edits.

\paragraph{AI Disclosures}

Of $238{,}428$ articles, $64$ matched a disclosure regex. Manual inspection found \emph{no} genuine self-disclosures of AI authorship; these hits were merely mentions of AI as part of the articles (e.g., AI tools, AI-generated songs or books, detectors). Edit summaries, talk pages, and deletion logs contain a self-disclosure for only $3$ of $1{,}560$ sampled articles ($0.2\%$), while other editors flag $66$ ($4.2\%$) as AI-generated (Appendix~\ref{app:wiki_history}).

\subsection{English News Articles}

\paragraph{Overall AI Prevalence}

Figure~\ref{fig:wiki_news}c shows the corresponding trajectory for English online news. Estimated prevalence in news rises earlier and faster than on Wikipedia, staying near the baseline through 2023, then climbing to a peak of $25.7\%$ per Desklib in July 2025. Averaged over 2025, $\hat{\pi}$ is $22.3\%$ per Desklib and $13.0\%$ per EditLens ($\Delta = 9.3$\,pp), the largest disagreement between the two detectors across the three corpora.

\paragraph{Topics}

The news topic breakdown shows a sharper concentration, partly inverted relative to the generic web. Under per-topic baselines, the leaders are \textit{economy \& business} ($38.5\%$ by 2025), \textit{technology \& AI} ($33.6\%$), \textit{opinion \& commentary} ($29.7\%$) and \textit{science \& environment} ($27.5\%$). Moving from the corpus baseline to per-topic baselines changes two entries sharply: \textit{politics \& government} falls from $20.9\%$ to $4.1\%$, as political reporting has one of the highest pre-ChatGPT floors ($17.5\%$), and \textit{opinion \& commentary} rises from $15.0\%$ to $29.7\%$, moving it from among the least affected news topics to among the most. \textit{Sports}, the fastest riser on the generic web, is the slowest in news ($7.5\%$).

\paragraph{AI Disclosures}

Of $994{,}919$ articles, $2{,}526$ matched at least one disclosure regex. The large majority are incidental (reporting on AI products, lawsuits, deepfakes, etc.). Judging from a manually reviewed random sample of $300$ matches, roughly $550$ are genuine disclosures ($95\%$ CI $440$-$670$; Appendix~\ref{app:disclosure_judge}), almost all of them publisher boilerplate, e.g., Rappler's repeated lead-in \textit{``Summary: This is AI generated summarization, which may have errors''} ($n{=}289$) and LiveMint's \textit{``Disclaimer: This is an AI-generated live blog\ldots''}; article-level notices are rare, such as a Yahoo Sports piece stating it \textit{``was written with the assistance of Castmagic, an AI tool.''} Relative to the corpus size, explicit disclosure remains extremely rare. The LLM judge finds $3$ further disclosures among $1{,}000$ sampled articles (Appendix~\ref{app:disclosure_judge}).

%% file: sec/6_discussion.tex
\section{Discussion}

Our analysis shows that the $34.0\%$ prevalence of AI text among recently published pages in spring 2025 (after correction) reported by \citet{dolezal2026impact} hides a sharply uneven distribution of AI-generated text across the web. On the generic web, AI text is concentrated in a small set of topics, \textit{sports}, \textit{real estate \& housing}, and \textit{science \& environment}, while in news it is concentrated in \textit{economy \& business} and \textit{technology \& AI}. Topics that are more experience-grounded (\textit{travel \& food}) or commentary-driven (\textit{opinion \& commentary}) remain less affected on the generic web, although \textit{opinion \& commentary} ranks among the most affected topics in news. The TLD breakdown reinforces this, as we find that even TLDs that share a dominant language diverge in AI exposure; for example, \texttt{.ca} reaches an estimated prevalence twice as high as that of \texttt{.com} by 2025 ($52.0\%$ vs $20.9\%$). Treating the web as a single distribution hence obscures where AI text actually concentrates.

Albeit unsurprising, the near-total absence of AI disclosure statements was among the most consistent trends across the analyzed domains. Only a single page in our generic-web sample contained a verified AI disclosure, none of the Wikipedia articles did, and in news, disclosures account for less than $0.1\%$ of articles. This is consistent with concurrent findings for online news publishers~\citep{russell2025ai} and suggests that voluntary disclosure is rare in practice. The disclosure obligations in Article 50 of the EU AI Act~\citep{aiact} did not yet apply during our sampling window, and so our data can serve as a baseline for measuring whether mandated disclosure fares better. We see this as evidence that labeling which relies on voluntary disclosure is unlikely to work on its own, and that provenance-side approaches (e.g., cryptographic content credentials~\citep{c2pa_spec, c2pa_privacy}) may be needed to re-establish authenticity. Such approaches are harder to implement for text, which makes them all the more important for research and policy to address.

Our two new datasets confirm that the global AI prevalence figure masks large differences between segments of the web. Wikipedia and online news' AI involvement grows at different rates, with news rising more steeply from mid-2024 onward, which may reflect the different production processes and incentives behind the two. In March 2026, after the end of our sampling window, the English-language Wikipedia community voted to prohibit LLM-generated article content~\citep{wikipedia_ai_policy, guardian2026wikipediabans}. The reported Wikipedia trajectory is, therefore, also a pre-policy baseline. We leave it for future work to measure whether the ban has been effective in practice.

Methodologically, our results suggest that the estimator is not tied to any particular detector. Desklib and EditLens differ in architecture, training, and raw floors, yet they produce consistent trends across all three corpora under the same estimator. On average, they differ by only $2.1$ percentage points. Prevalence studies can rely on open detectors such as Desklib or EditLens, as long as their behavior on human text for the same distribution is understood.

\paragraph{Future Work} We see two major gaps that our analysis does not address. The first is social media. Our corpus comes from the open web indexed by the Internet Archive / Wayback Machine, and does not cover social media platforms such as Instagram, X, or TikTok, where the production volumes, recommendation dynamics, and disclosure norms differ substantially. Some recent studies have started to characterize AI-generated content on Reddit, Medium, and Quora~\citep{la2025machines, matatov2024examining, sun2025we}, but a fine-grained breakdown of the kind we present here, across communities, threads, and structural roles, remains unexplored. The second gap is multimodality. Our results describe text only, but the same pages may increasingly contain AI-generated imagery or video~\citep{chandra2025deepfake, croitoru2024deepfake}. Repeating these measurements on imagery and video would give a more complete picture of the footprint of generative AI on the web.

\paragraph{Limitations} Our work has several limitations. (1) While the utilized corpus is carefully sampled from the Wayback Machine~\citep{garg2025longitudinal}, its approximately $21{,}000$ pages do not support reliable estimates for all TLDs, since many TLDs are rare in the sample. (2) Detector behavior may drift as generation systems evolve~\citep{fraser2025detecting, sadasivan2025can}; our validation covers this window and does not bound that drift. (3) The page-structure results rest on region texts of median $138$ words, with small samples for \textit{footer} and \textit{comments}, and Desklib's weaker performance on HTML-embedded text affects the attribution of page scores to regions more than our other results. (4) The three corpora are sampled at different granularities. (5) All reported figures are lower bounds, since $\hat{\pi}$ assumes that detectors score AI text at their ceiling, which does not hold for AI-assisted text (Appendix~\ref{app:estimator}). (6) Neither detector's training data is fully documented, so differences between segments may partly reflect detector bias; per-topic baselines and the agreement between two independently developed detectors reduce this concern but cannot rule it out. (7) All three corpora are English-only, so our findings do not speak to AI text in other languages.

\paragraph{Ethical Considerations} Our estimates hold only for subsets of documents, and raw detector scores flag a substantial share of human-written text (see \emph{Detector Behavior} in Results), so neither our datasets nor our scores should be used to judge individual documents.

%% file: sec/7_conclusion.tex
\section{Conclusion}

We make four contributions. (1) We provide a fine-grained breakdown of AI-generated text on the open web, mapping its distribution across top-level domains, $12$ topical categories, page regions, and ad-monetization signals on a representative Wayback Machine corpus. (2) We cast the Rogan-Gladen correction~\citep{rogan1978estimating} as a general estimator based on a mixture model, show that its conventional form holds for fully generated and fails for AI-assisted text, and recover known mixing proportions to within $1.3$ percentage points under two detectors built on different architectures by different groups. (3) We contribute two purpose-built datasets---a Wikipedia sample and a large-scale news sample---that allow us to study notable segments that the general web sample cannot cover at sufficient resolution. (4) Using $11$ disclosure patterns, we find that this content is rarely disclosed as AI-generated. Across all three corpora, genuine disclosures are limited to a single generic-web page and roughly $550$ news articles, almost all of them publisher boilerplate.

Our primary result is that AI text on the web appears to be far from uniformly distributed. We offer this as a baseline against which future analyses, on social media, on image and video modalities, and the governance questions, can be measured.

%% file: sec/8_ai_usage.tex
\section*{AI Usage Disclosure}
AI was used to write code and to assist in executing experiments. It was also used to improve the clarity of author-written text and to assist with figure and \LaTeX{} formatting. The content and intellectual contributions remain those of the human authors.

%% file: app/A_data.tex
\section{Data}
\label{app:data}

\newsavebox{\topicsharebox}
\newsavebox{\topicfigbox}
\newdimen\topicpairwd
\newdimen\topicfight
\newcommand{\topictablepair}[3]{%
  \topicpairwd=0.48\linewidth
  \sbox{\topicsharebox}{%
    \begin{minipage}{\topicpairwd}%
    \footnotesize\setlength{\tabcolsep}{4pt}%
    \renewcommand{\arraystretch}{1.0}%
    \vspace{0.5em}
    \begin{tabular*}{\linewidth}{@{\extracolsep{\fill}}l r@{}}
    \hline
    Topic & Share (\%)\\
    \hline
    #1
    \hline
    \end{tabular*}%
    \end{minipage}%
  }%
  \sbox{\topicfigbox}{\includegraphics[width=\topicpairwd]{fig/fig_topic_share_#3.pdf}}%
  \topicfight=\dimexpr\ht\topicfigbox+\dp\topicfigbox\relax
  \noindent
  \begin{minipage}[t]{\topicpairwd}
  \vspace{0pt}%
  \begin{minipage}[t][\topicfight][t]{\linewidth}
  \usebox{\topicsharebox}%
  \vfill
  \end{minipage}%
  \captionof{table}{\textbf{Topic distribution: #2.}}
  \label{tab:topic_#3}
  \end{minipage}\hfill
  \begin{minipage}[t]{\topicpairwd}
  \vspace{0pt}%
  \centering
  \usebox{\topicfigbox}%
  \captionof{figure}{\textbf{Topic shares: #2.}}
  \label{fig:topic_share_#3}
  \end{minipage}%
}

\subsection{Generic Web}
\label{app:data_web}

\begin{figure}[h]
    \raggedright
    \includegraphics[width=0.5\linewidth]{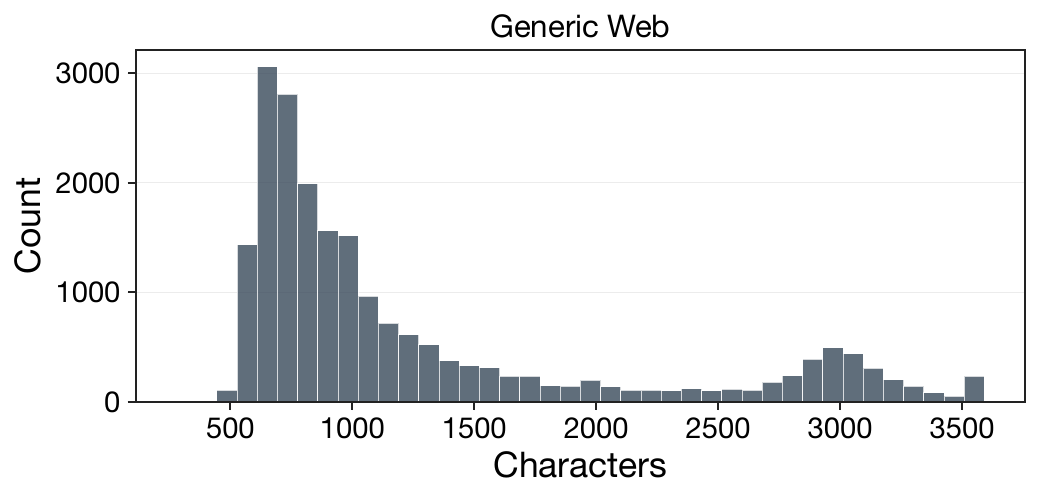}
    \caption{\textbf{Length distribution: Generic Web.} Histogram of per-page character counts (display capped at the 99th percentile).}
    \label{fig:len_web}
\end{figure}

\topictablepair{%
crime \& courts & 0.9 \\
economy \& business & 12.8 \\
entertainment \& culture & 7.4 \\
health \& medicine & 8.9 \\
opinion \& commentary & 8.5 \\
politics \& government & 5.8 \\
real estate \& housing & 6.2 \\
science \& environment & 12.6 \\
sports & 6.0 \\
technology \& AI & 13.1 \\
travel \& food & 9.6 \\
war \& conflict & 8.1 \\
}{Generic Web}{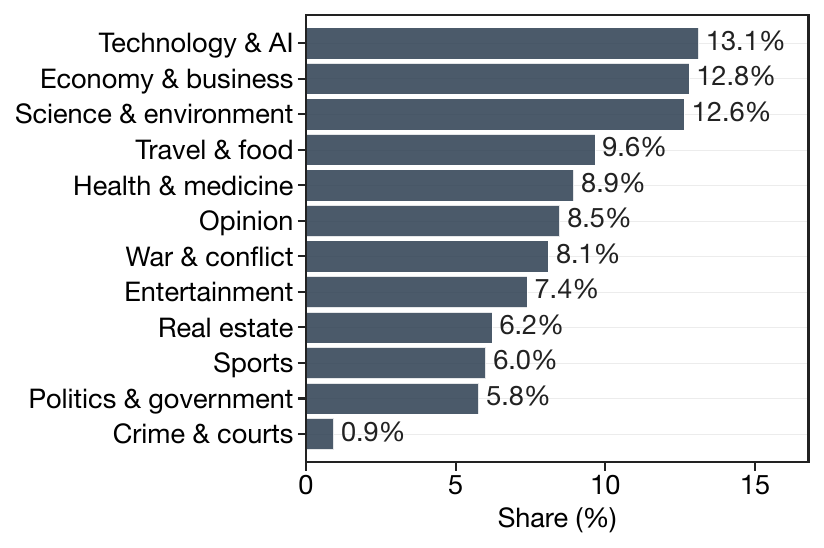}

\vspace{0.6em}
Representative page examples for this sample (title, URL, screenshot, analyzed text for AI prediction, and detector prediction) are given in Appendix~\ref{app:examples_web}.

\FloatBarrier

\subsection{English Wikipedia Articles}
\label{app:data_wiki}

\begin{figure}[h]
    \raggedright
    \includegraphics[width=0.5\linewidth]{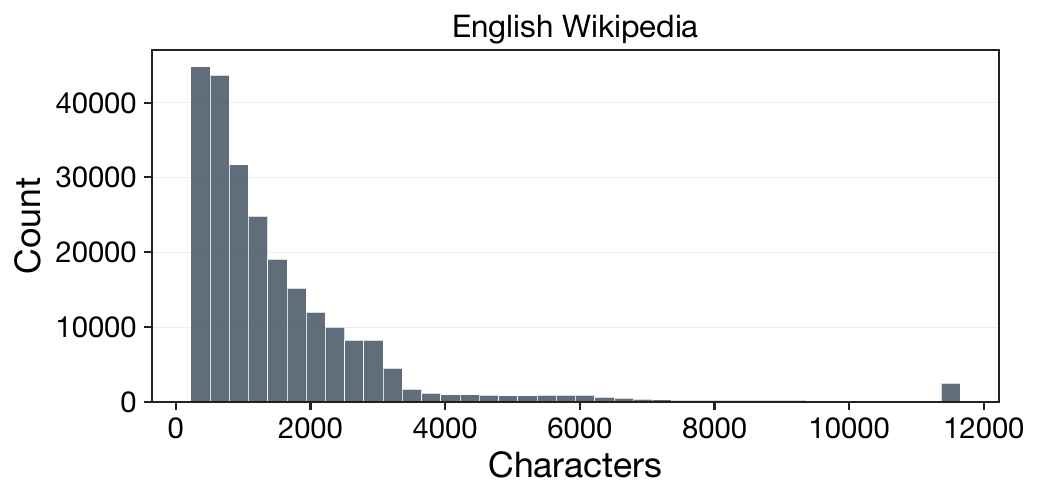}
    \caption{\textbf{Length distribution: English Wikipedia.} Histogram of per-article character counts (display capped at the 99th percentile).}
    \label{fig:len_wiki}
\end{figure}

\topictablepair{%
crime \& courts & 4.0 \\
economy \& business & 8.1 \\
entertainment \& culture & 10.4 \\
health \& medicine & 1.9 \\
opinion \& commentary & 10.2 \\
politics \& government & 12.0 \\
real estate \& housing & 6.3 \\
science \& environment & 7.8 \\
sports & 18.1 \\
technology \& AI & 11.3 \\
travel \& food & 2.5 \\
war \& conflict & 7.4 \\
}{English Wikipedia (per article)}{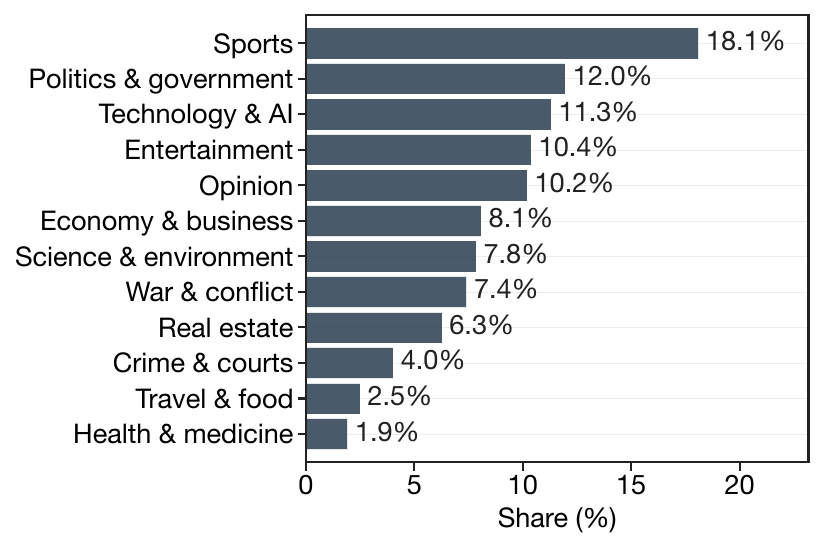}

\vspace{0.6em}
Representative article examples for this sample are given in Appendix~\ref{app:examples_wiki}.

\FloatBarrier

\subsection{Coverage of the Wikipedia Sample}
\label{app:wiki_coverage}

Table~\ref{tab:wiki_coverage} compares the number of articles in our sample with Wikimedia's official count of new content pages for each year~\citep{wikimedia_stats}. Overall, the sample covers $39.7\%$ of new pages, and this share is stable over time (between $38.2\%$ and $40.5\%$ per year), and so the selection does not drift in a way that would bias trends. The official count already excludes redirects, which make up $71.1\%$ of new main-namespace pages, and deleted pages, so the gap consists mainly of articles whose text falls below our $50$-word minimum. Articles deleted before our August-September 2025 query are missing from both counts; excluding deleted redirects, they amount to $13.1\%$ of the official count. Wikipedia's public creation, move, and deletion logs show that $69.1\%$ of these deletions happen within $30$ days of creation, and so most deletions of every year's articles precede our query. As high-scoring articles are deleted more often (Figure~\ref{fig:wiki_trajectory}a), these deletions can lower $\hat{\pi}$ by at most $7.3$ percentage points in 2025, and by about $3.7$ points under the deletion rates of Figure~\ref{fig:wiki_trajectory}a.

\begin{table}[h]
\centering
\small
\input{tab/tbl_wiki_coverage}
\caption{\textbf{Coverage of the Wikipedia sample.} Official counts of new content pages on English Wikipedia from the Wikimedia Analytics API, against the articles in our sample. Deleted before query: non-redirect pages created that year and deleted before September 2025.}
\label{tab:wiki_coverage}
\end{table}

\FloatBarrier

\subsection{English News Articles}
\label{app:data_news}

\begin{figure}[h]
    \raggedright
    \includegraphics[width=0.5\linewidth]{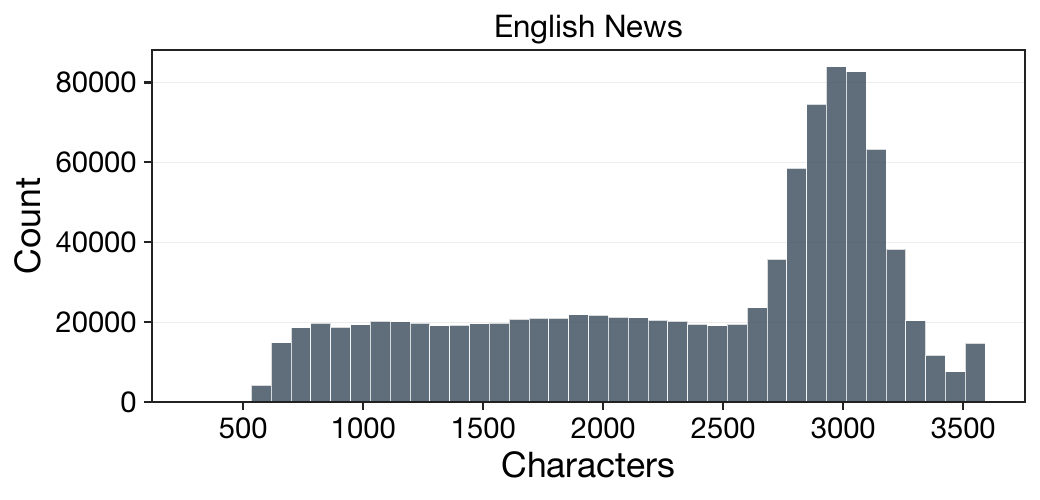}
    \caption{\textbf{Length distribution: English News.} Histogram of per-article character counts (display capped at the 99th percentile).}
    \label{fig:len_news}
\end{figure}

\topictablepair{%
crime \& courts & 11.6 \\
economy \& business & 6.9 \\
entertainment \& culture & 10.3 \\
health \& medicine & 5.3 \\
opinion \& commentary & 10.7 \\
politics \& government & 7.0 \\
real estate \& housing & 6.0 \\
science \& environment & 8.3 \\
sports & 16.3 \\
technology \& AI & 4.6 \\
travel \& food & 9.1 \\
war \& conflict & 3.7 \\
}{English News}{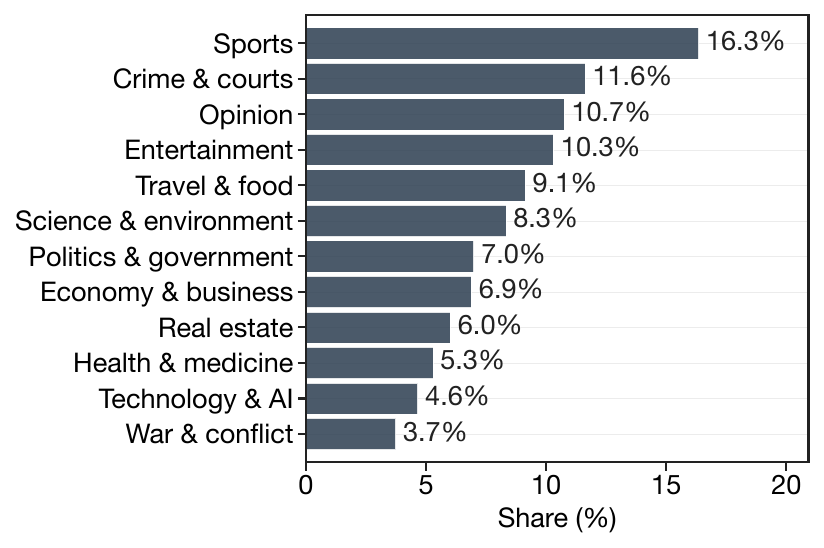}

\vspace{0.6em}
Representative article examples for this sample are given in Appendix~\ref{app:examples_news}.

\FloatBarrier

\clearpage

%% file: tab/tbl_wiki_coverage.tex
\begin{tabular}{@{}lrrrr@{}}
\toprule
Year & New pages (official) & Deleted before query & Articles in sample & Coverage \\
\midrule
2022 (Jun-Dec) & 105,135 & 16,890 & 40,158 & 38.2\% \\
2023 & 187,928 & 27,836 & 75,860 & 40.4\% \\
2024 & 195,298 & 23,740 & 79,157 & 40.5\% \\
2025 (Jan-Jul) & 112,378 & 10,180 & 43,253 & 38.5\% \\
\midrule
Total & 600,739 & 78,646 & 238,428 & 39.7\% \\
\bottomrule
\end{tabular}

%% file: app/B_examples.tex
\section{Dataset Examples}
\label{app:dataset_examples}

\makeatletter
\newsavebox{\exampleshotbox}
\newsavebox{\exampletextbox}
\newdimen\examplespace
\newcommand{\exampleshotfile}{}
\newcommand{\exampleshot}[1]{\renewcommand{\exampleshotfile}{#1}}
\newenvironment{exampletext}
  {\par\penalty\@M\setbox\exampletextbox\vbox\bgroup\color@begingroup}
  {\par\color@endgroup\egroup
   \sbox{\exampleshotbox}{\includegraphics[width=\dimexpr\linewidth-2\fboxsep-2\fboxrule\relax]{\exampleshotfile}}%
   \ifdim\pagegoal=\maxdimen \examplespace=\textheight \else \examplespace=\dimexpr\pagegoal-\pagetotal\relax \fi
   \advance\examplespace by -\ht\exampletextbox
   \advance\examplespace by -\dp\exampletextbox
   \advance\examplespace by -2\fboxsep
   \advance\examplespace by -2\fboxrule
   \advance\examplespace by -3\baselineskip
   \ifdim\examplespace<\ht\exampleshotbox
     \ifdim\examplespace>0.67\ht\exampleshotbox
       \sbox{\exampleshotbox}{\includegraphics[width=\dimexpr\linewidth-2\fboxsep-2\fboxrule\relax,height=\examplespace,keepaspectratio]{\exampleshotfile}}%
     \fi
   \fi
   \begin{center}\fbox{\usebox{\exampleshotbox}}\end{center}
   \unvbox\exampletextbox\par}
\makeatother

\subsection{Generic Web Examples}
\label{app:examples_web}

We show four representative examples from this sample. For each example we include the page title, source URL, a full-width screenshot, the text retained in our dataset, and the detector prediction (AI-generated vs.\ not AI-generated).\par\vspace{0.6em}

\subsubsection*{Example 1: Inclusive accommodations and services}

\exampleshot{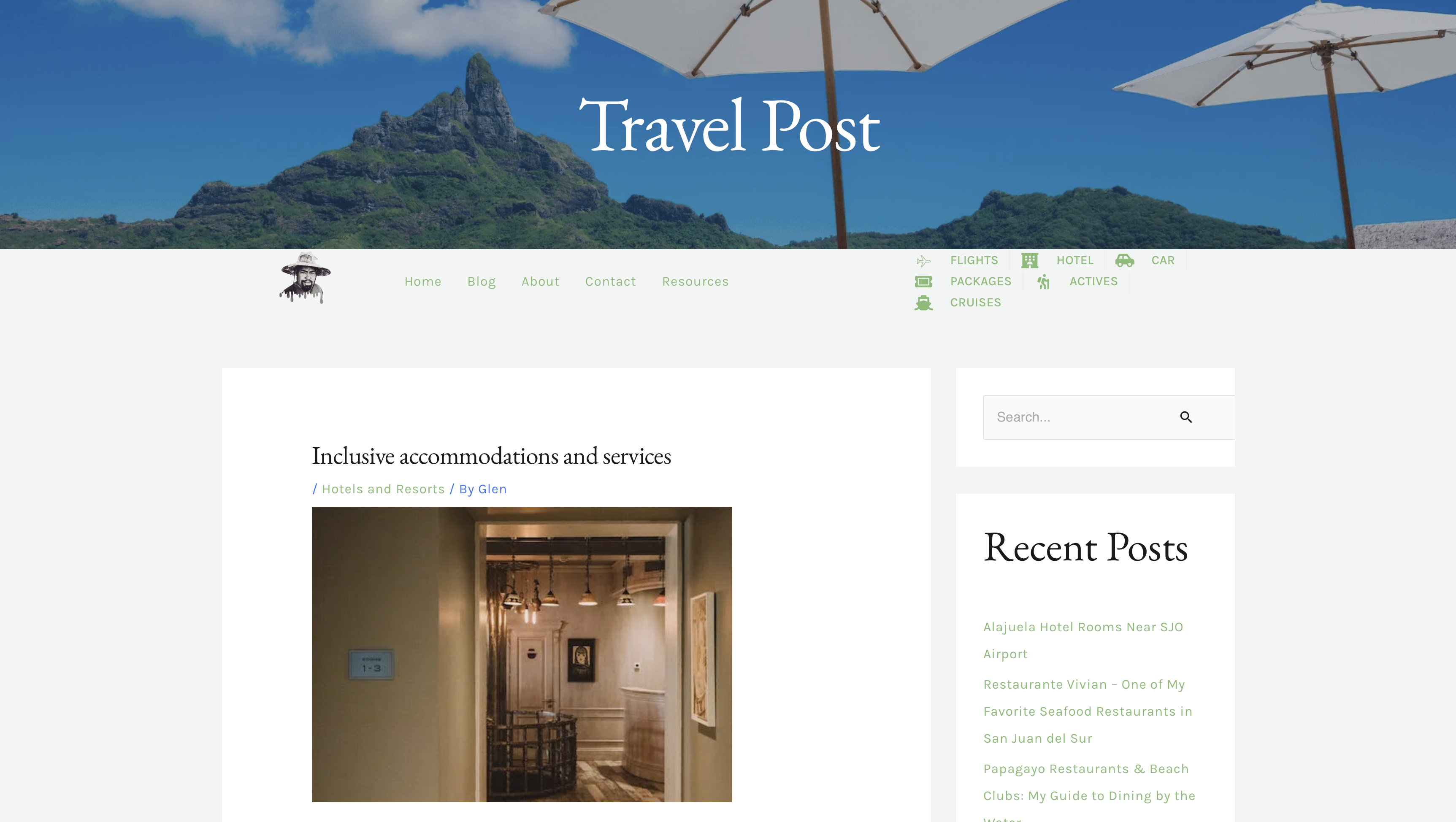}
\begin{exampletext}
\textbf{Link}\\
\url{https://travelwithglen.com/inclusive-accommodations-and-services/}

\textbf{Analyzed Text for AI Prediction}\\
\begin{quote}
\small 10. Make sure your customer service is accessible: Make sure your customer service is accessible by providing customer service representatives who are trained on how to interact with people with disabilities.In conclusion, inclusive accommodations and services are essential for creating an equitable and accessible environment for all people. They provide a way for people with disabilities to participate in activities and access services that they may not otherwise be able to access. Inclusive accommodations and services also help to create a more inclusive and welcoming environment for everyone. By providing these services, organizations can ensure that everyone is able to participate and benefit from their services.
\end{quote}

\textbf{Prediction}\\
Predicted as AI-generated.
\end{exampletext}

\clearpage
\subsubsection*{Example 2: The Role of Robotics in Disaster Response and Recovery}

\exampleshot{fig/examples/web_machinery_directory.png}
\begin{exampletext}
\textbf{Link}\\
\url{https://machinery.directory/the-role-of-robotics-in-disaster-response-and-recovery/}

\textbf{Analyzed Text for AI Prediction}\\
\begin{quote}
\small As a robotics engineer, I am incredibly excited about the potential of robots in disaster response and recovery. In recent years, we have already seen some robots being deployed in disaster scenarios, such as after earthquakes or hurricanes, to assist in search and rescue operations. These robots are equipped with advanced sensors and cameras, allowing them to navigate through rubble and potentially hazardous environments to locate survivors. However, the future of robotics in disaster response goes beyond just rescue missions. Robots can be used in the cleanup and recovery efforts as well, helping to remove debris and rebuild infrastructure. With advancements in artificial intelligence and machine learning, robots can also be trained to analyze data and assist in decision-making during emergency situations. Ultimately, the integration of robotics in disaster response and recovery will revolutionize the way we approach and mitigate the impact of natural disasters.
\end{quote}

\textbf{Prediction}\\
Predicted as AI-generated.
\end{exampletext}

\clearpage
\subsubsection*{Example 3: How to Prepare for a Major Poker Tournament}

\exampleshot{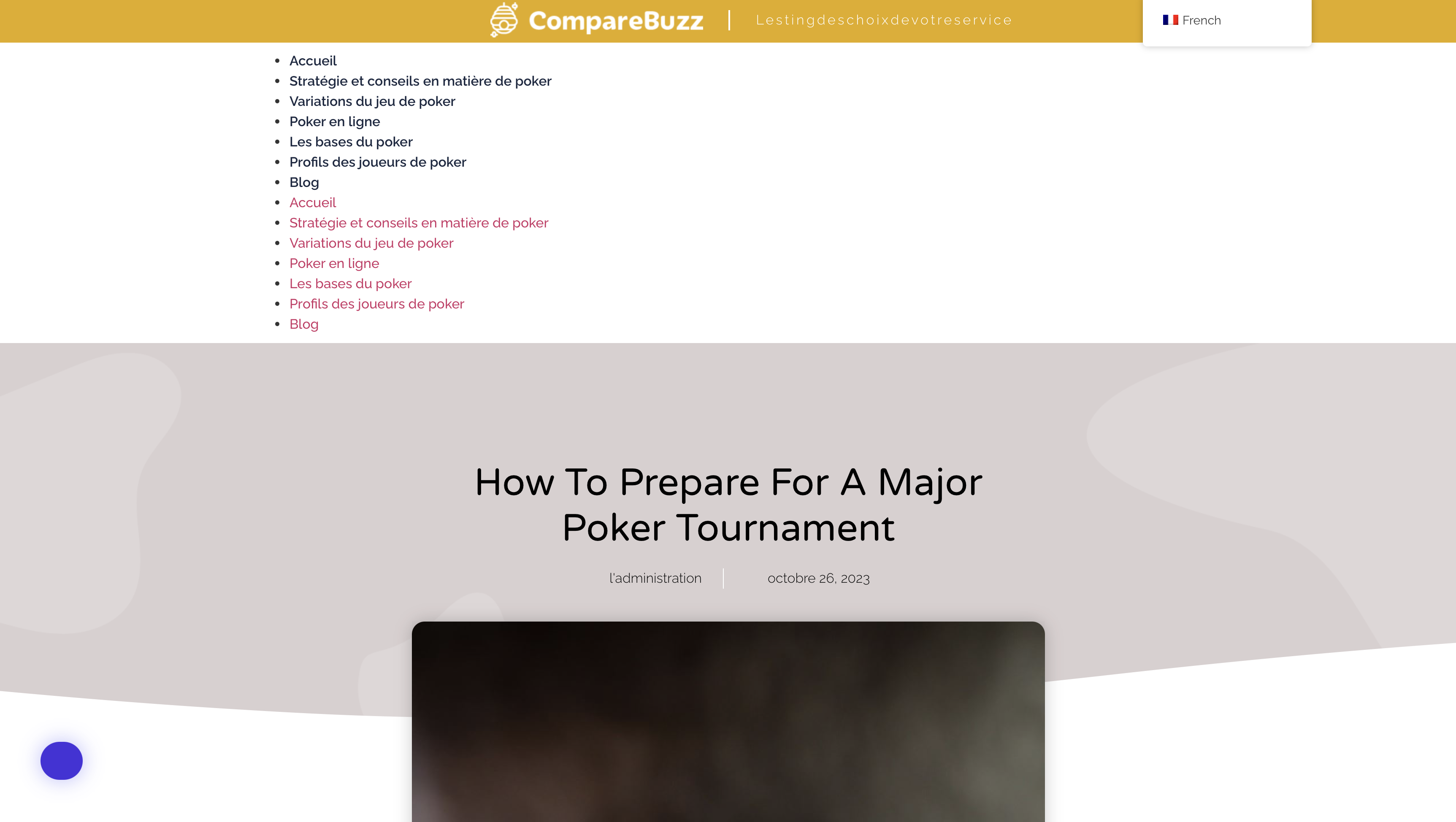}
\begin{exampletext}
\textbf{Link}\\
\url{https://www.comparebuzz.net/fr/how-to-prepare-for-a-major-poker-tournament/}

\textbf{Analyzed Text for AI Prediction}\\
\begin{quote}
\small Furthermore, it is crucial to take note of the playing styles of your opponents. Are they tight, only playing premium hands, or are they loose, playing a wide range of hands? Understanding their tendencies can help you determine the range of hands they are likely to have in a given situation. For instance, if a player is known for playing tight, you can assume that they have a strong hand when they choose to bet or raise. On the other hand, if a player is loose, they may be more likely to bluff or play weaker hands. By adapting your strategy to exploit these tendencies, you can maximize your profits and minimize your losses.
\end{quote}

\textbf{Prediction}\\
Predicted as AI-generated.
\end{exampletext}

\clearpage
\subsubsection*{Example 4: Avocado Oil -- Multi-Vitamin for Hair \& Skin}

\exampleshot{fig/examples/web_nanoil_ca.png}
\begin{exampletext}
\textbf{Link}\\
\url{https://nanoil.ca/blog/post/avocado-oil-multi-vitamin-for-hair-skin}

\textbf{Analyzed Text for AI Prediction}\\
\begin{quote}
\small Regular application of avocado oil to hair and its use for body and face revitalization, repair of dry brittle nails will surely give desired effects. This oil strongly enhances even extremely dry, rough skin or lifeless hair. Thanks to the oil, your hair will gain moisture and resilience, in other words, it will stop brittling and crumbling, the ends will be secured against splitting and destruction. Avocado oil also ensures that hair follicles will be enhanced and stimulated to work. It delivers essential vitamins to hair matrix and initiates divisions in cells so wisps will no no longer fall out in excess and in consequence hair will stop thinning. Strong and healthy bulbs generate nicer hair, which gains volume and thickness as well as grows more quickly.
\end{quote}

\textbf{Prediction}\\
Predicted as not AI-generated.
\end{exampletext}

\clearpage
\subsection{English Wikipedia Examples}
\label{app:examples_wiki}

We show four representative examples from this sample. For each example we include the page title, source URL, a full-width screenshot, the text retained in our dataset, and the detector prediction (AI-generated vs.\ not AI-generated).\par\vspace{0.6em}

\subsubsection*{Example 1: Ruy de Sequeira}

\exampleshot{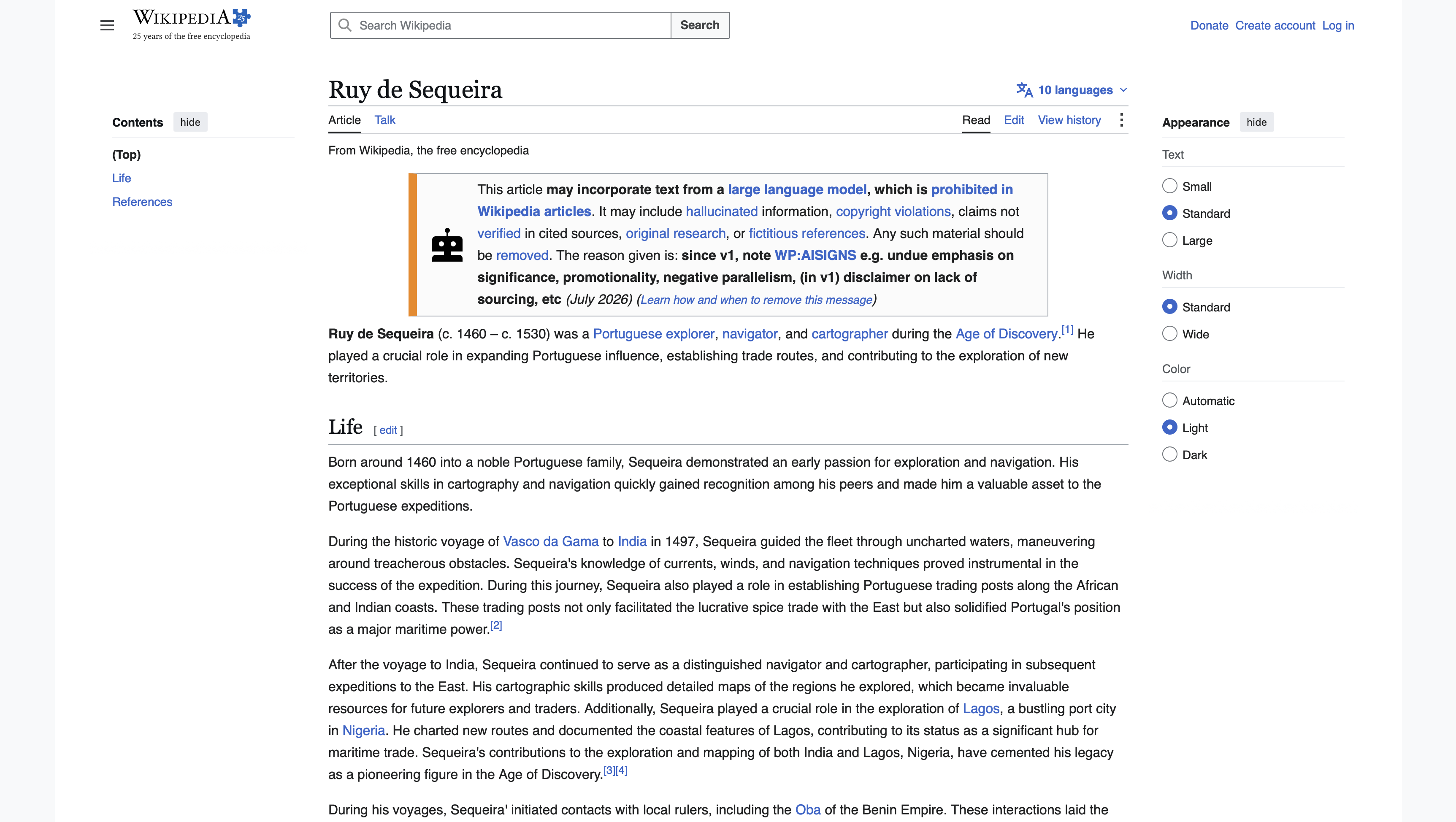}
\begin{exampletext}
\textbf{Link}\\
\url{https://en.wikipedia.org/wiki/Ruy_de_Sequeira}

\textbf{Analyzed Text for AI Prediction}\\
\begin{quote}
\small Ruy de Sequeira (c. 1460 -- c. 1530) was a renowned Portuguese explorer, navigator, and cartographer during the Age of Discovery. He played a crucial role in expanding Portuguese influence, establishing trade routes, and contributing to the exploration of new territories. Born around 1460 into a noble Portuguese family, Sequeira demonstrated an early passion for exploration and navigation. His exceptional skills in cartography and navigation quickly gained recognition among his peers and made him a valuable asset to the Portuguese expeditions. Sequeira's most notable contribution came during the historic voyage of Vasco da Gama to India in 1497. As a skilled pilot, he guided the fleet through uncharted waters, expertly maneuvering around treacherous obstacles. Sequeira's knowledge of currents, winds, and navigation techniques proved instrumental in the success of the expedition. During this journey, Sequeira played a pivotal role in establishing Portuguese trading posts along the African and Indian coasts. These trading posts not only facilitated the lucrative spice trade with the East but also solidified Portugal's position as a major maritime power. Sequeira's expertise extended beyond the first voyage to India. He continued to serve as a distinguished navigator and cartographer, participating in subsequent expeditions to the East. His meticulous cartographic skills produced detailed maps of the regions he explored, which became invaluable resources for future explorers and traders. Additionally, Sequeira played a crucial role in the exploration of Lagos, a bustling port city in Nigeria. Through his navigational prowess, he charted new routes and documented the coastal features of Lagos, contributing to its status as a significant hub for maritime trade. Sequeira's contributions to the exploration and mapping of both India and Lagos, Nigeria, have cemented his legacy as a pioneering figure in the Age of Discovery. In addition to his navigational prowess, Sequeira's diplomatic interactions were noteworthy. During his voyages, he initiated contacts with local rulers, including the Oba of the Benin Empire. These interactions laid the foundation for limited trade [...]
\end{quote}

\textbf{Prediction}\\
Predicted as AI-generated.
\end{exampletext}

\clearpage
\subsubsection*{Example 2: Central bank independence}

\exampleshot{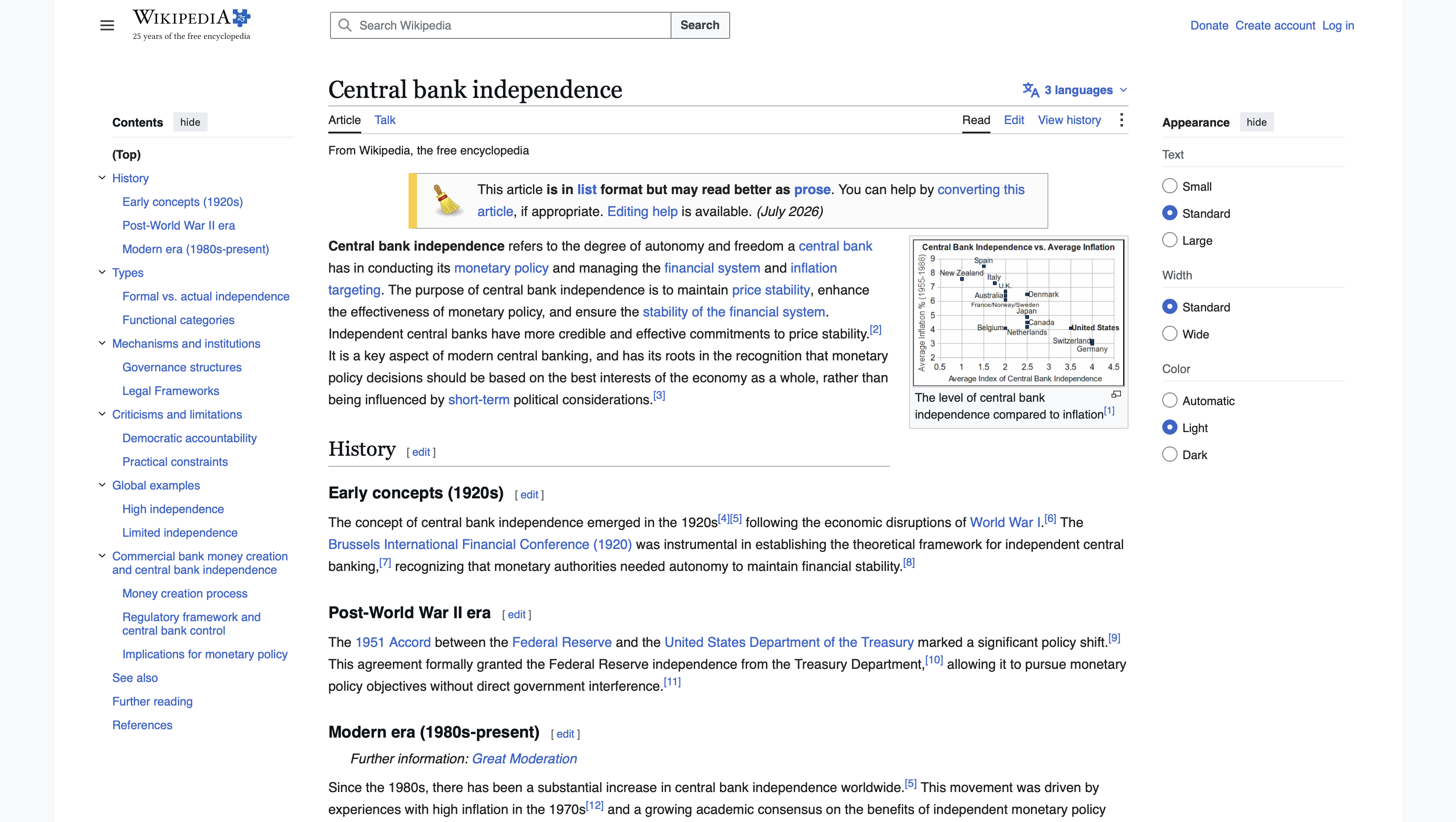}
\begin{exampletext}
\textbf{Link}\\
\url{https://en.wikipedia.org/wiki/Central_bank_independence}

\textbf{Analyzed Text for AI Prediction}\\
\begin{quote}
\small Central Bank Independence refers to the degree of autonomy and freedom a central bank has in conducting its monetary policy and managing the financial system. It is a key aspect of modern central banking, and has its roots in the recognition that monetary policy decisions should be based on the best interests of the economy as a whole, rather than being influenced by short-term political considerations. The concept of central bank independence emerged in the late 20th century, as many countries were struggling with high inflation and a growing recognition that monetary policy needed to be independent from political influence. The idea was that central banks should be free to make monetary policy decisions that were in the best interest of the economy, rather than being swayed by short-term political considerations. The purpose of central bank independence is to enhance the effectiveness of monetary policy and ensure the stability of the financial system. Independent central banks are better able to carry out their mandates, which include maintaining price stability, ensuring the stability of the financial system, and implementing monetary policy. By being free from political influence, central banks can focus on long-term goals, such as controlling inflation and ensuring stability, rather than responding to short-term political pressures. Central bank independence can be classified in various ways. One common classification is based on the extent of the central bank's autonomy, which can be either formal or actual. Formal independence refers to the legal provisions that guarantee the central bank's autonomy, such as its mandate, its organizational structure, and the procedures for appointing its leaders. Actual independence refers to the practical independence that the central bank enjoys in practice, taking into account factors such as its political and institutional environment, its relationship with the government, and the level of transparency and accountability in its operations. Another common classification of central bank independence is based on the extent to which the central bank is free from government control. This can be either formal or actual, [...]
\end{quote}

\textbf{Prediction}\\
Predicted as AI-generated.
\end{exampletext}

\clearpage
\subsubsection*{Example 3: Samuel Charters Macpherson}

\exampleshot{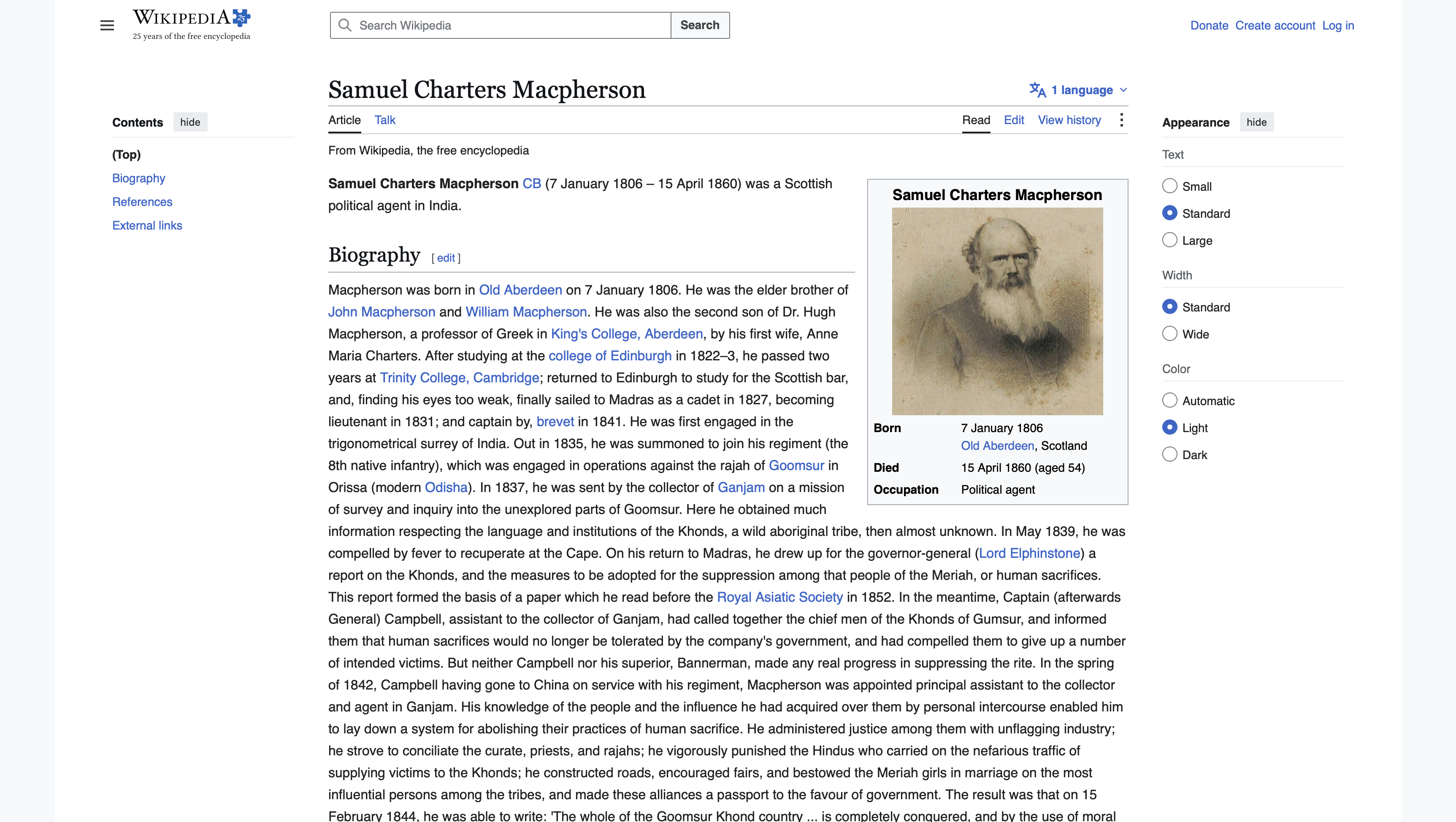}
\begin{exampletext}
\textbf{Link}\\
\url{https://en.wikipedia.org/wiki/Samuel_Charters_Macpherson}

\textbf{Analyzed Text for AI Prediction}\\
\begin{quote}
\small have thwarted him, and the Madras government temporised, and gave Macpherson no efficient support. A Hindu, who had been appointed Zamindar's agent for Khond affairs, was secretly encouraging the Meriah sacrifices, and thus enriching himself with bribes. He obtained the support of Macpherson's superiors, and when in November 1845 Macpherson, having been appointed ' governor-general's agent for the suppression of Meriah sacrifice and female infanticide in the hill tracts of Orissa,' proceeded to extend his measures to Boad, a district north of Gumsur, the Hindu's sons raised a rebellion and attacked the camp of the agent. Macpherson was thus compelled to resort to coercive measures ; but Bannerman withheld the assistance of troops. The Madras government, too, sent to the disturbed districts a brigadier-general, with the power of superseding Macpherson-- a power of which he instantly availed himself; and not content with that, he not only ordered Macpherson and his assistants, and everybody connected with his agency, to withdraw from the country, but summarily dismissed the native officers from the public service. Colonel Campbell, the old rival and opponent of Macpherson, was then appointed agent in his place, and charges were sent in against him, which, after an inquiry lasting a year and a half, were declared by the commissioner, Mr. (afterwards Sir) John Peter Grant, appointed to investigate them, to be unfounded. Meanwhile, the measures adopted by Macpherson for the suppression of the insurrection had already borne fruit ; and the brigadier-general had little difficulty in crushing the enemy. Lord Dalhousie, who was now governor-general, declared that nothing could compensate Macpherson for the treatment he had undergone. In August 1853 Macpherson returned to India from sick-leave to Europe. He was appointed in succession agent at Benares and at Bhopal, but in July 1854, being then brevet-major, he was transferred to the more important post of Gwalior, the capital of Sindhia, the most powerful native ruler in Central India. The agent, Sir Robert North Hamilton [q. v.], supported Macpherson's policy in everything. Sindhia's minister, Dinkar Rao, was a [...]
\end{quote}

\textbf{Prediction}\\
Predicted as not AI-generated.
\end{exampletext}

\clearpage
\subsubsection*{Example 4: Bewitched (Andy Summers and Robert Fripp album)}

\exampleshot{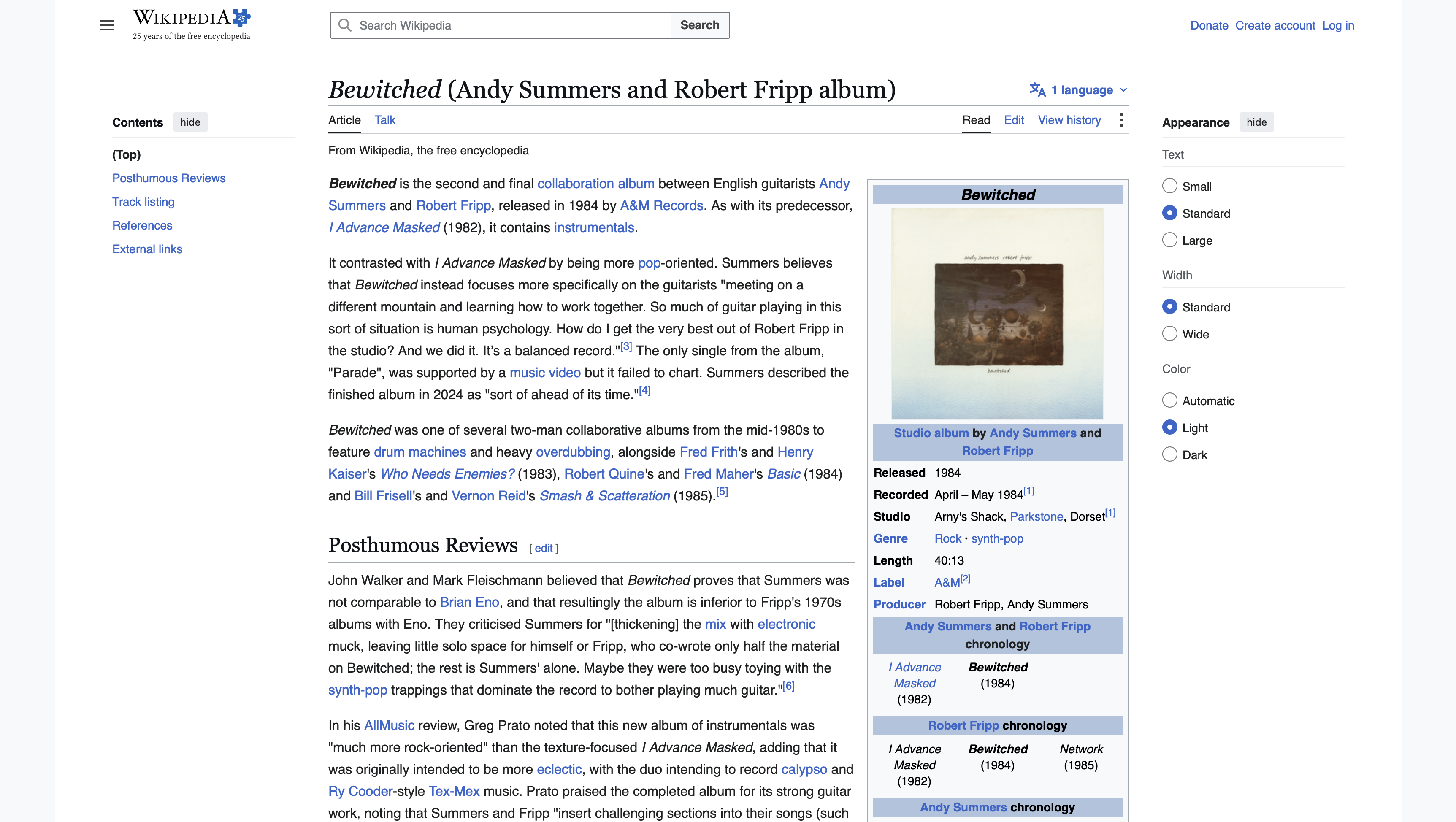}
\begin{exampletext}
\textbf{Link}\\
\url{https://en.wikipedia.org/wiki/Bewitched_(Andy_Summers_and_Robert_Fripp_album)}

\textbf{Analyzed Text for AI Prediction}\\
\begin{quote}
\small Bewtiched is the second and final collaboration album between English guitarists Andy Summers and Robert Fripp, released in 1984 by A\&M Records. As with its predecessor, I Advance Masked (1982), it comprises of instrumentals. It contrasted with I Advance Masked by being more pop-oriented. Summers believes that Bewitched instead focuses more specifically on the guitarists "meeting on a different mountain and learning how to work together. So much of guitar playing in this sort of situation is human psychology. How do I get the very best out of Robert Fripp in the studio? And we did it. It's a balanced record." The only single from the album, "Parade", was supported by a music video but it failed to chart. Summers described the finished album in 2024 as "sort of ahead of its time." John Walker and Mark Fleischmann believed that Bewitched proves that Summers was not comparable to Brian Eno, and that resultingly the album is inferior to Fripp's 1970s albums with Eno. They criticised Summers for "[thickening] the mix with electronic muck, leaving little solo space for himself or Fripp, who co-wrote only half the material on Bewitched; the rest is Summers' alone. Maybe they were too busy toying with the synth-pop trappings that dominate the record to bother playing much guitar." In his AllMusic review, Greg Prato noted that this new album of instrumentals was "much more rock-oriented" than the texture-focused I Advance Masked, adding that it was originally intended to be more eclectic, with the duo intending to record calypso and Ry Cooder-style Tex-Mex music. Prato praised the completed album for its strong guitar work, noting that Summers and Fripp "insert challenging sections into their songs (such as the 7/4 time signature in 'Maquillage'), without making them seem like an obvious attempt to impress fellow musicians. Although '80s-sounding electronic drums are primarily used for backbeats (such as the track 'Train'), it doesn't take away from the album's charm." Bewitched was one of several two-man collaborative albums from the mid-1980s to feature drum machines and heavy overdubbing, alongside Fred Frith's and Henry Kaiser's Who Needs Enemies? (1983), Robert [...]
\end{quote}

\textbf{Prediction}\\
Predicted as not AI-generated.
\end{exampletext}

\clearpage
\subsection{English News Examples}
\label{app:examples_news}

We show four representative examples from this sample. For each example we include the page title, source URL, a full-width screenshot, the text retained in our dataset, and the detector prediction (AI-generated vs.\ not AI-generated).\par\vspace{0.6em}

\subsubsection*{Example 1: UFC Fight Night 217 discussion thread}

\exampleshot{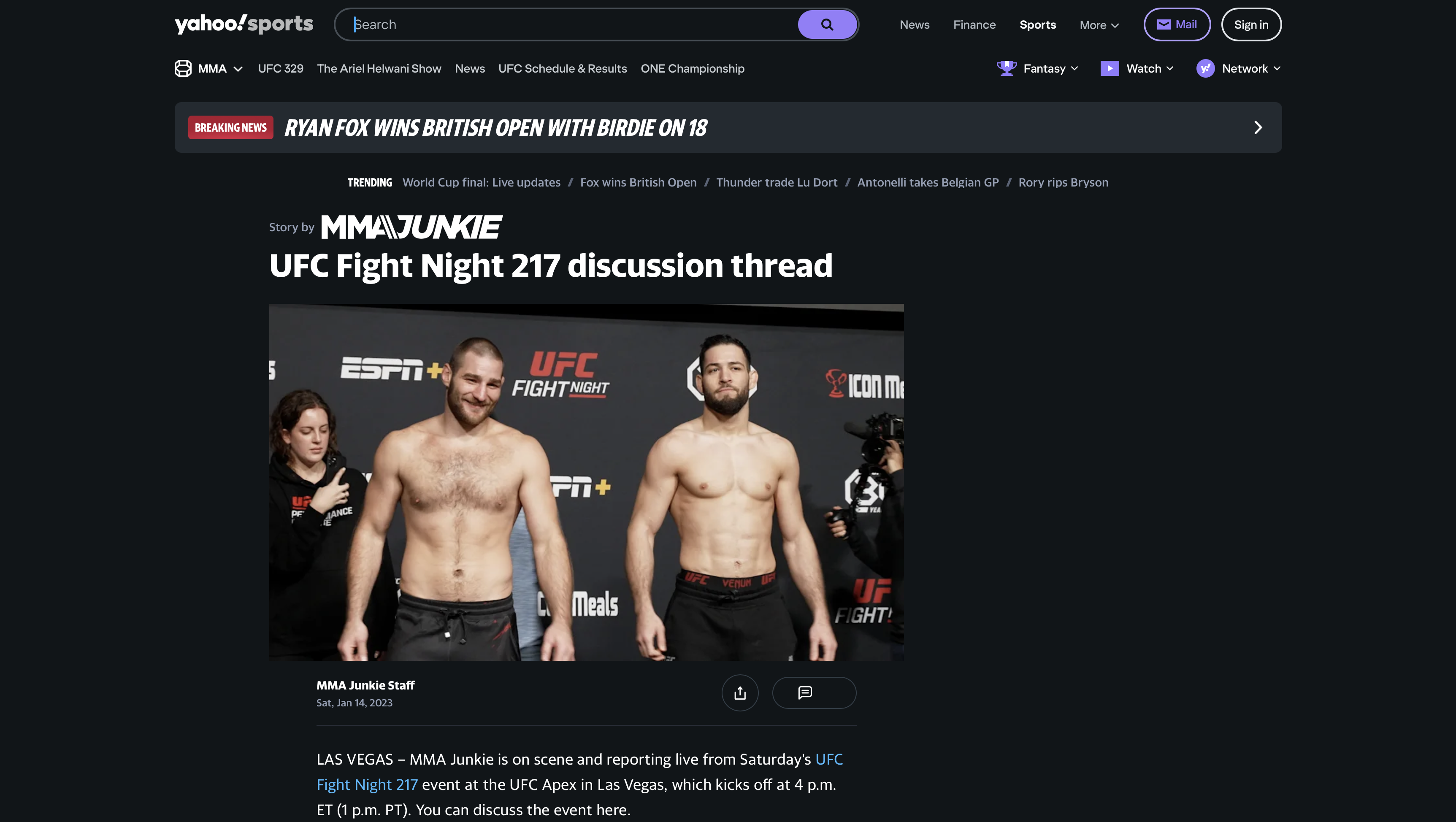}
\begin{exampletext}
\textbf{Link}\\
\url{https://sports.yahoo.com/ufc-fight-night-217-discussion-124416742.html}

\textbf{Analyzed Text for AI Prediction}\\
\begin{quote}
\small UFC Fight Night 217 discussion thread LAS VEGAS -- MMA Junkie is on scene and reporting live from Saturday's UFC Fight Night 217 event at the UFC Apex in Las Vegas, which kicks off at 4 p.m. ET (1 p.m. PT). You can discuss the event here. Be sure to follow along with the latest card updates in our UFC Fight Night 217 live results post, and then discuss the event in the comments section below. Round-by-round updates and official results begin at approximately 4 p.m. ET for the preliminary card and 7 p.m. ET for the main card. For more on the card, visit MMA Junkie's event hub for UFC Fight Night 217. Story originally appeared on MMA Junkie
\end{quote}

\textbf{Prediction}\\
Predicted as AI-generated.
\end{exampletext}

\clearpage
\subsubsection*{Example 2: Celebrities pay tribute to Olivia Newton-John following her death}

\exampleshot{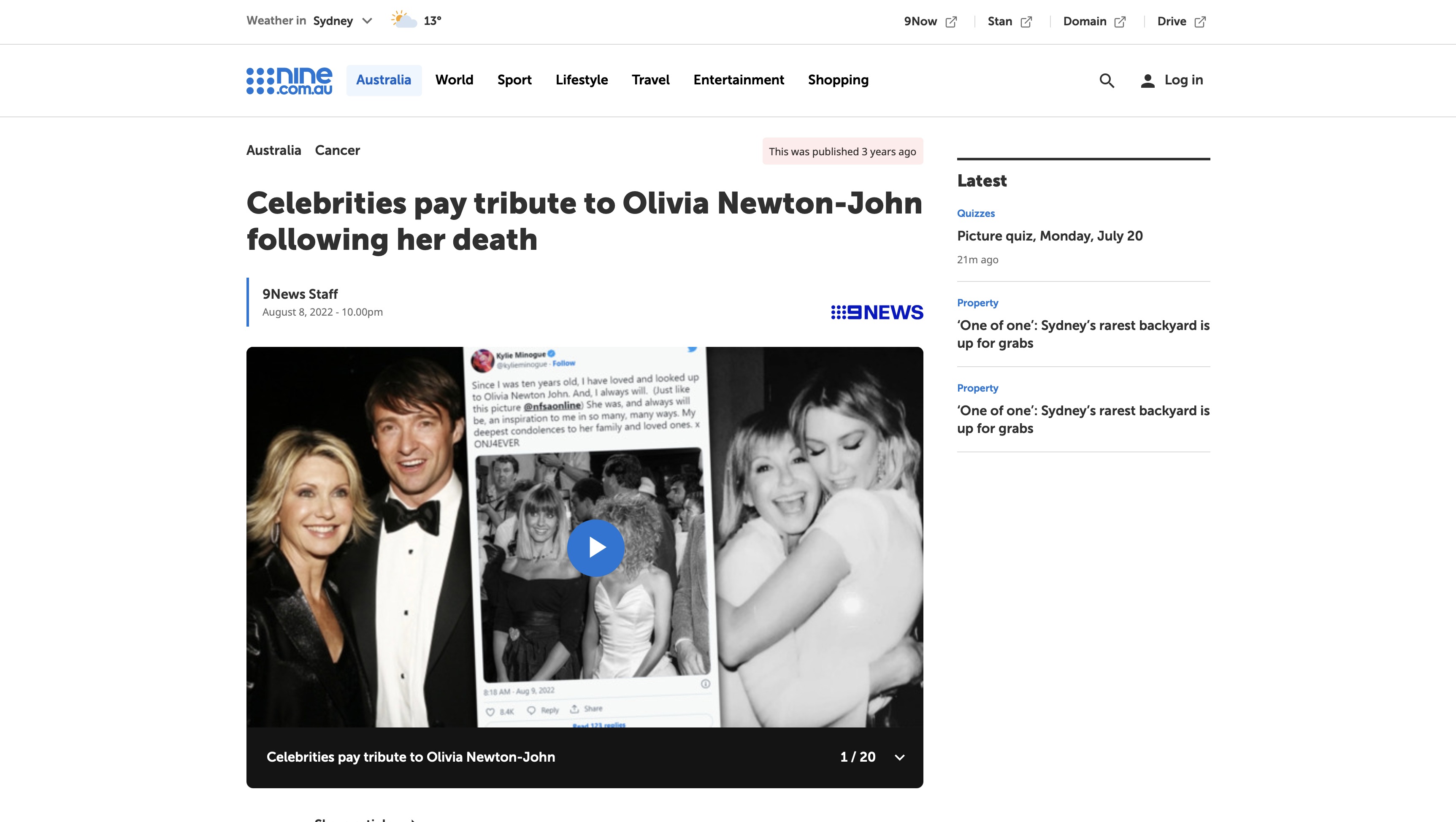}
\begin{exampletext}
\textbf{Link}\\
\url{https://www.nine.com.au/australia-news/celebrities-pay-tribute-to-beloved-aussie-star-olivia-newton-john-following-her-death-20220809-p5yjm6.html}

\textbf{Analyzed Text for AI Prediction}\\
\begin{quote}
\small Tributes have been pouring in for beloved Australian star Olivia Newton-John after she died this morning following a 30-year battle with breast cancer. "We ask that everyone please respect the family's privacy during this very difficult time." Olivia Newton-John: A life in pictures Many of Newton-John's famous friends, including her Grease co-star John Travolta, have taken to social media to pay tribute to the Australian singer and actress. "My dearest Olivia, you made all of our lives so much better," the actor wrote on Instagram. "Your impact was incredible. I love you so much. We will see you down the road and we will all be together again. Yours from the first moment I saw you and forever! Your Danny, your John!" Aussie icon Molly Meldrum has issued a heartfelt tribute, saying Newton-John's death has left him heartbroken as she was family. "Tonight, the stars will shine a little brighter and I am heartbroken," Meldrum said. "Livvy, as I call her, was one of those rare people who had a profound effect on the world and the people in it. Her purity was real, her passion for life was unwavering. "A Grammy Award-winning recording artist, an extraordinary wife, mother and humanitarian, Liv's tireless work has changed millions of lives and her legacy will live on forever. "To me, Liv is family. My heart is broken. There simply will never be another like her." Aussie singer and actress Delta Goodrem  who portrayed the iconic star in the 2018 biopic Olivia Newton-John: Hopelessly Devoted to You  wrote on Twitter that the Grease star was like family to her. "The whole world will feel this heartbreak today because the entire world felt Olivia's unmatched light," Goodrem wrote. "A force for good. A force of nature. Strong and kind. my mentor, my friend, my inspiration, someone who always guided me she was always there for me." "Family to me. I don't have all the words I would like to say today but I hope everyone will join in celebrating our beloved Olivia, her heart, soul, talent, courage, grace I love you forever." Another Aussie icon, Kylie Minogue, also shared how Newton-John had inspired her from a young age. "Since I was ten years old. I have loved and [...]
\end{quote}

\textbf{Prediction}\\
Predicted as AI-generated.
\end{exampletext}

\clearpage
\subsubsection*{Example 3: Worst Montana Weather Conditions So Far This Winter Might Arrive This Week}

\exampleshot{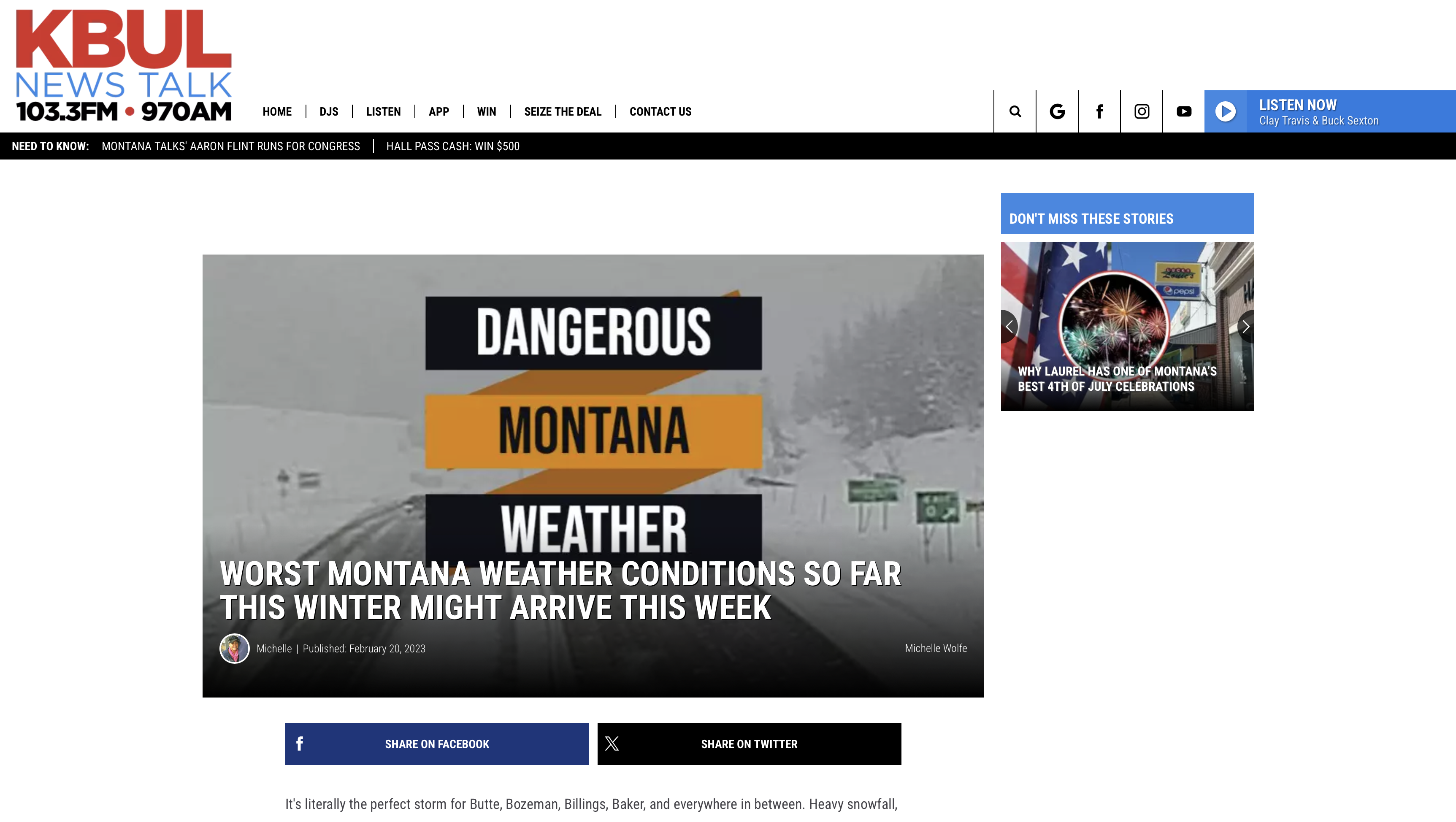}
\begin{exampletext}
\textbf{Link}\\
\url{https://kbulnewstalk.com/ixp/13/p/worst-montana-weather-conditions-so-far-this-winter-might-arrive-this-week/}

\textbf{Analyzed Text for AI Prediction}\\
\begin{quote}
\small Worst Montana Weather Conditions So Far This Winter Might Arrive This Week It's literally the perfect storm for Butte, Bozeman, Billings, Baker, and everywhere in between. Heavy snowfall, dangerous winds, and drastically cold temperatures are expected across most of Montana. Don't be surprised if Emergency Travel Only statements are issued. It's not just one or two winter storm issues we're expecting across Montana. Just about every crappy winter condition you could ask for is coming, pretty much at the same time. This week could get very dangerous on the roads if these forecasts are correct. Plan ahead, be prepared and stay off the roads if you can. The fewer cars on the road, the fewer chances for trouble. Up to a foot of snow is possible, with 40 to 50+ MPH winds, and then dangerously cold air temps of -10 to -15 degrees will plague several Montana counties...especially in the higher elevations. NOTE: Even if these forecasts are "kind of right", this is going to be a very unpleasant week of weather with dangerous conditions. This is a good week to play it safe. February in Montana ain't nothing to mess with. - WINTER STORM WARNING REMAINS IN EFFECT UNTIL 11 PM WEDNESDAY. - WHAT...Heavy snow expected. Total snow accumulations between 1 and 3 feet, depending on location. (See below for more specific amounts) - Total snow accumulations of 7 to 15 inches possible along and north of Highway 12, including over MacDonald Pass. - 3 to 6 inches along the I-90 corridor between Drummond and Homestake Pass. - Blowing and drifting snow as winds gust to 40 mph, dangerously cold wind chills and a freeze up on roadways is possible Tuesday evening with an arctic front passage. - Total snow accumulations between 1 and 2 feet in the Little Belt and Highwood Mountains. - Total snow accumulations of 5 to 8 inches possible. Winds could gust as high as 45 mph for Petroleum, Garfield, and Phillips Counties. - WHERE...Butte, Georgetown Lake, Highway 12 Garrison to Elliston, Homestake Pass, and MacDonald Pass, portions of central, north central, and southwest Montana. Bozeman area to Billings, and also Yellowstone National Park. - WHEN...Until 11 PM Wednesday. - IMPACTS...Roads, and [...]
\end{quote}

\textbf{Prediction}\\
Predicted as not AI-generated.
\end{exampletext}

\clearpage
\subsubsection*{Example 4: Breaking Baz: The Musical Comedy Romance Of 'Guys \& Dolls'; James Corden Eyes Return To London Stage; The Marvel Of Julianne Moore In 'Sharper'}

\exampleshot{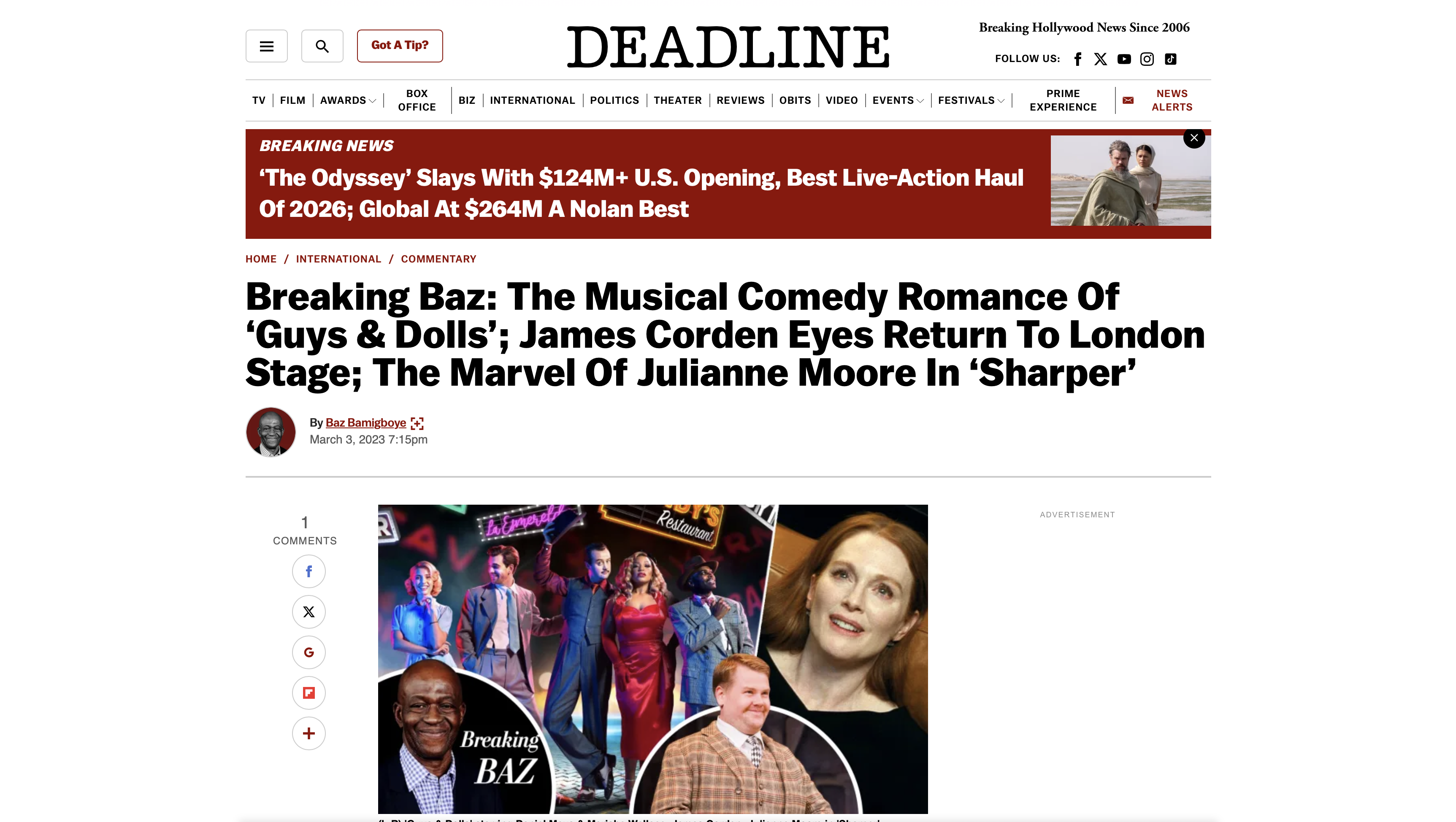}
\begin{exampletext}
\textbf{Link}\\
\url{https://deadline.com/2023/03/guys-and-dolls-london-theatre-james-corden-stage-return-julianne-moore-sharper-1235278653/}

\textbf{Analyzed Text for AI Prediction}\\
\begin{quote}
\small Breaking Baz: The Musical Comedy Romance Of 'Guys \& Dolls'; James Corden Eyes Return To London Stage; The Marvel Of Julianne Moore In 'Sharper' Comedy is what we need right now, says Nicholas Hytner (The History Boys, The Madness of King George), who ran London's National Theatre for a decade. It's fine to have heavy-lifting dramas by Ibsen or Schiller, but boy-oh-boy laugher is an increasingly uplifting necessity. Which is where Guys \& Dolls and James Corden, post his life on The Late Late Show, come in. Hytner, partnered with longtime executive Nick Starr, now own and control London's Bridge Theatre and is overseeing a fully immersive revival of the classic Broadway musical Guys \& Dolls, choreographed by Dame Arlene Phillips (Strictly Come Dancing) and now in early previews. It stars Daniel Mays (The Long Shadow, 1917) as Nathan Detroit, Andrew Richardson (A Call to Spy) as Sky Masterson, Celinde Schoenmaker (Rocketman) as Sarah Brown and Marisha Wallace (Aladdin) as long-suffering Miss Adelaide. Cedric Neal plays Nicely-Nicely Johnson. Also in the cast are Jordan Castle, Cornelius Clarke, Cameron Johnson, Anthony O'Donnell, Mark Oxtoby, Ryan Pidgen and Katy Secombe. Corden ends his The Late Late Show experience with CBS this summer. Hytner has spoken with Corden about what he wants to do when he touches down in the UK. One of the things he's definite about is recharging his stage skills with a return to One Man, Two Guvnors, in which he gave a masterclass in physical comedy winning him a Tony on Broadway. ``We're nudging that into place at the moment,'' Hytner tells me. Corden, he says, would do the show either at the Bridge or in the West End at the end of this year, or early in 2024. Hytner directed the original production in 2011 at the National when, needing to add lighter fare to an otherwise ``serious'' season, he commissioned Richard Bean to adapt Carlo Goldoni's Servant of Two Masters with Corden as its star. Cal McCrystal, a director, writer, actor and a trained circus clown, was hired as associate director to develop physical comedy routines and create a comedic vocabulary for the show. I happened to be at its first preview. Laughed myself silly. I [...]
\end{quote}

\textbf{Prediction}\\
Predicted as not AI-generated.
\end{exampletext}

\FloatBarrier

\clearpage

%% file: app/C_topic_taxonomy.tex
\section{Deriving the Topic Taxonomy}
\label{app:taxonomy}

\subsection{Why an External Taxonomy}

We start from the seventeen top-level terms of IPTC Media Topics~\citep{iptc_mediatopics}, which are routinely used for content classification by news organizations. While the IPTC framework allows for a finer classification, our sample sizes would not support it.

The mapping is shown in Table~\ref{tab:iptc_map}. Eight of our twelve categories have direct counterparts, and three are adjusted by us: we merge ``Environment'' with the science part of ``Science and technology'' into \textit{science \& environment}, split \textit{technology \& AI} out of ``Science and technology'', and add \textit{real estate \& housing}, which has no IPTC counterpart. The remaining category, \textit{opinion \& commentary}, has no IPTC counterpart either, since it is a genre rather than a subject.

Seven IPTC terms do not have a standalone category in our scheme: ``Disaster and accident'', ``Education'', ``Human interest'', ``Labour'', ``Religion'', ``Society'', and ``Weather''. Documents on these subjects are absorbed by whichever of our categories is nearest in embedding space.

\begin{table}[h]
\centering
\small
\input{tab/tbl_iptc_map}
\caption{\textbf{Mapping from our categories to IPTC Media Topics.}}
\label{tab:iptc_map}
\end{table}

\subsection{Selecting Category Keywords}
\label{app:keywords}

\citet{king2017keyword} observe that most studies select category keywords ad hoc, and that the resulting findings are largely shaped, and often biased, by this choice. \citet{dibona2024sampled} demonstrate this empirically for social media sampling.

We strive to mitigate these concerns by using the IPTC definitions as our seed descriptions and by employing an iterative centroid procedure that calibrates these definitions to the distribution at hand, as described in Section~\ref{sec:topics}.

\citet{zhang2023wordppr} expand a seed set by building a word co-occurrence graph and iteratively selecting terms that optimize retrieval precision and recall, until no additional collection is required. We did not apply this procedure, since it requires relevance judgments at each round, which is not practical across our three corpora.

\clearpage

%% file: tab/tbl_iptc_map.tex
\begin{tabular}{@{}lll@{}}
\toprule
Our category & IPTC top-level term & Relation \\
\midrule
\textit{crime \& courts} & Crime, law and justice & direct \\
\textit{economy \& business} & Economy, business and finance & direct \\
\textit{entertainment \& culture} & Arts, culture, entertainment and media & direct \\
\textit{health \& medicine} & Health & direct \\
\textit{politics \& government} & Politics & direct \\
\textit{sports} & Sport & direct \\
\textit{travel \& food} & Lifestyle and leisure & direct \\
\textit{war \& conflict} & Conflict, war and peace & direct \\
\textit{science \& environment} & Science and technology $+$ Environment & merged \\
\textit{technology \& AI} & Science and technology & split out \\
\textit{real estate \& housing} & --- & added \\
\textit{opinion \& commentary} & --- & genre, not subject \\
\midrule
\multicolumn{3}{@{}l@{}}{\textit{IPTC terms with no counterpart in our scheme:} Disaster \& accident;}\\
\multicolumn{3}{@{}l@{}}{Education; Human interest; Labour; Religion; Society; Weather.}\\
\bottomrule
\end{tabular}

%% file: app/D_topic_categories.tex
\section{Topic Categories}
\label{app:topics}

The full set of $12$ topic categories used throughout the paper, in alphabetical order, is:

\begin{enumerate}
    \item Crime \& courts
    \item Economy \& business
    \item Entertainment \& culture
    \item Health \& medicine
    \item Opinion \& commentary
    \item Politics \& government
    \item Real estate \& housing
    \item Science \& environment
    \item Sports
    \item Technology \& AI
    \item Travel \& food
    \item War \& conflict
\end{enumerate}

\clearpage

%% file: app/E_disclosure_regex.tex
\section{AI Disclosure Regex Patterns}
\label{app:ai_disclosure_patterns}

The following $11$ case-insensitive regex patterns were used to identify candidate disclosures of AI authorship in normalized page text (lowercased, with punctuation replaced by spaces):

\begin{enumerate}
    \item \texttt{\textbackslash b ai generated \textbackslash b}
    
    \item \texttt{\textbackslash b generated (by|with|using) (ai|artificial intelligence|chatgpt|openai) \textbackslash b}
    
    \item \texttt{\textbackslash b created (by|with|using) (ai|artificial intelligence|chatgpt|openai) \textbackslash b}
    
    \item \texttt{\textbackslash b written (by|with|using) (ai|artificial intelligence|chatgpt|openai) \textbackslash b}
    
    \item \texttt{\textbackslash b ai assisted \textbackslash b}
    
    \item \texttt{\textbackslash b machine generated \textbackslash b}
    
    \item \texttt{\textbackslash b automatically generated \textbackslash b}
    
    \item \texttt{\textbackslash b partially generated \textbackslash b}
    
    \item \texttt{\textbackslash b this content was generated \textbackslash b}
    
    \item \texttt{\textbackslash b (generated|created|written) (by|with|using) chatgpt \textbackslash b}
    
    \item \texttt{\textbackslash b (generated|created|written) (by|with|using) openai \textbackslash b}
\end{enumerate}

\subsection{LLM-Judge Verification}
\label{app:disclosure_judge}

To estimate how many disclosures the patterns miss, we sample $1{,}000$ documents per corpus uniformly at random and ask Claude Opus 5.5 whether each text states that it, or part of it, was written or assisted by AI, quoting the relevant passage. We also run the judge on the pattern matches (all of them on the generic web and Wikipedia, and a random $300$ in news) to estimate the patterns' precision, and manually review every positive judgment. On the generic web, the judge sees only the extracted text that we score, which omits page footers such as the notice on \texttt{re-how.net}. Table~\ref{tab:disclosure_judge} reports the results.

\begin{table}[h]
\centering
\small
\input{tab/tbl_disclosure_judge}
\caption{\textbf{LLM-judge verification of AI disclosures.} Confirmed: positive judgments that, on manual review, disclose AI or automated generation of the text itself. Missed by patterns: confirmed disclosures that match no pattern. Not confirmed: notices that a story was produced with Data Skrive's or other automation technology, which does not establish AI generation of the text, and notices of AI audio narration or AI images.}
\label{tab:disclosure_judge}
\end{table}

\subsection{Wikipedia Edit Histories}
\label{app:wiki_history}

On Wikipedia, editors are asked to disclose LLM use in the edit summary~\citep{wikipedia_llm_info}, and AI use may also be raised on talk pages and in deletion discussions, none of which appear in the article text itself. For $1{,}560$ articles (the $560$ articles of the survivorship analysis and $1{,}000$ random articles created in 2025), we hence retrieve every revision's edit summary, the talk page, and the deletion-log entries from the Wikimedia dumps~\citep{wikimedia_dumps} and the MediaWiki Action API~\citep{mediawiki_api}, and apply the same patterns, additional AI keywords (e.g., ``LLM,'' ``ChatGPT''), and the LLM judge. Table~\ref{tab:wiki_history} reports the share of articles with an AI disclosure in each source.

\begin{table}[h]
\centering
\small
\input{tab/tbl_wiki_history}
\caption{\textbf{AI disclosures in Wikipedia edit histories.} Articles out of $1{,}560$. Self-disclosure: the article's author or editor states that they used AI. Flagged by other editors: AI-generated tags, removals of LLM text, and LLM-based deletions.}
\label{tab:wiki_history}
\end{table}

\clearpage

%% file: tab/tbl_disclosure_judge.tex
\begin{tabular}{@{}lrrrr@{}}
\toprule
Corpus & $n$ sampled & Judge positives & Confirmed & Missed by patterns \\
\midrule
Generic Web & 1,000 & 0 & 0 & 0 \\
Wikipedia & 1,000 & 0 & 0 & 0 \\
News & 1,000 & 10 & 3 & 3 \\
\midrule
\multicolumn{5}{@{}l@{}}{\textit{Pattern precision (confirmed / matched):} web 0/12, Wikipedia 0/65, news 65/300}\\
\bottomrule
\end{tabular}

%% file: tab/tbl_wiki_history.tex
\begin{tabular}{@{}lrr@{}}
\toprule
Source & Self-disclosure & Flagged by other editors \\
\midrule
Article text & 0 (0.0\%) & - \\
Edit summaries & 2 (0.1\%) & 28 (1.8\%) \\
Talk pages & 1 (0.1\%) & 22 (1.4\%) \\
Deletion log & 0 (0.0\%) & 23 (1.5\%) \\
\midrule
Any source & 3 (0.2\%) & 66 (4.2\%) \\
\bottomrule
\end{tabular}

%% file: app/F_ad_providers.tex
\section{Ad Providers}
\label{app:ad_providers}
The full set of $29$ ad-network and tracker providers used in our detection pipeline is: \textit{AdThrive / Raptive}; \textit{Amazon Publisher Services}; \textit{AppNexus}; \textit{Commission Junction};
  \textit{Criteo}; \textit{Google Ad Manager}; \textit{Google AdSense}; \textit{Google Tag Manager}; \textit{Impact}; \textit{Index Exchange}; \textit{Magnite / Rubicon}; \textit{MGID}; \textit{Mediavine};
  \textit{Meta Audience Network}; \textit{Microsoft / Xandr}; \textit{OneTrust}; \textit{OpenX}; \textit{Outbrain}; \textit{Prebid.js}; \textit{PubMatic}; \textit{Quantcast}; \textit{Revcontent};             
  \textit{ShareASale}; \textit{Sharethrough}; \textit{Sovrn}; \textit{Taboola}; \textit{TripleLift}; \textit{Unruly}; and \textit{Verizon Media / Yahoo}.

\clearpage
\clearpage

%% file: app/G_html_regions.tex
\section{HTML Region Heuristics}
\label{app:html_regions}

Each DOM element with extracted text is assigned to a region by matching its tag name, element ID, and CSS classes, as well as those of its ancestors, against patterns common in web markup. \textit{Main content} generally sits in \texttt{<article>} or \texttt{<main>}, and its IDs and class names often include keywords such as \texttt{content}, \texttt{post}, \texttt{entry}, or \texttt{story}. \textit{Headers and navigation} generally sit in \texttt{<header>} or \texttt{<nav>}, with keywords such as \texttt{header}, \texttt{nav}, \texttt{menu}, or \texttt{topbar}. \textit{Sidebars} generally sit in \texttt{<aside>}, with keywords such as \texttt{sidebar}, \texttt{widget}, or \texttt{rail}. \textit{Footers} generally sit in \texttt{<footer>}, with keywords such as \texttt{footer} or \texttt{colophon}. \textit{Comments} have no dedicated tag, but their IDs and class names often include \texttt{comment}, \texttt{disqus}, or \texttt{respond}. An element matching none of these patterns is labeled \textit{unknown}.

We do not interpret \textit{unknown} as a page region in the results, as beyond elements that our patterns fail to match, it also collects pages whose markup does not carry a proper semantic structure. This is often the case for websites that rely on generic \texttt{<div>} nesting with machine-generated names for their \texttt{id} and \texttt{class} attributes.

\clearpage

%% file: app/H_detector_robustness.tex
\section{Detector Robustness}
\label{app:robustness}

This appendix reports the detector checks that support \emph{Implementation Details} in Methods. Throughout, ``pre-ChatGPT'' refers to content archived before November 30, 2022, which can reasonably be expected to be human-written.

\clearpage
\subsection{Per-Topic False-Positive Rates}
\label{app:topic_fpr}

Different topics carry different writing conventions, and the most formulaic registers (e.g., match reports, listings, and financial summaries) are those most likely to be mistaken for generated text. For every topic in every corpus, Table~\ref{tab:topic_fpr} hence reports the raw Desklib positive rate on pre-ChatGPT text at both thresholds, alongside $\hat{\pi}$ for the same cells under the corpus-level baseline. As these raw rates vary substantially across topics, we do not threshold raw scores for any prevalence estimate in this work. A corpus-level baseline removes the detector's floor on human-written text shared across all topics. This, however, does not fix the floor specific to each topic, as can be seen in the case of pre-ChatGPT web text. The prevalence should be zero here, and yet \textit{technology \& AI} still comes out at $17.9\%$ and \textit{economy \& business} at $13.6\%$, while \textit{travel \& food} comes out at $0.0\%$. In the results, we hence use a separate baseline for each topic.

\begin{table}[h]
\centering
\scriptsize
\input{tab/tbl_topic_fpr}
\caption{\textbf{Per-topic detector behavior on pre-ChatGPT text.} Raw Desklib positive rates vary widely by topic, and a corpus-level baseline leaves a topic-specific residual of up to $19.0\%$.}
\label{tab:topic_fpr}
\end{table}

\subsection{Running EditLens at Corpus Scale}
\label{app:calibration}

\begin{figure}[h]
\centering
\includegraphics[width=\linewidth]{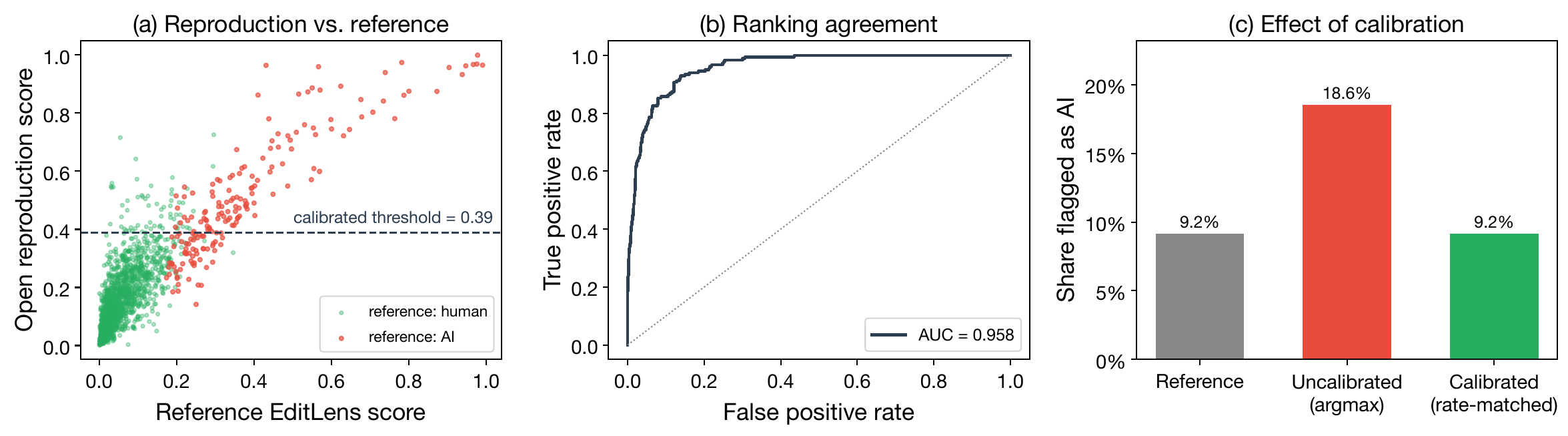}
\caption{\textbf{Calibrating the local EditLens model against the Pangram API.} (a) Local EditLens score against Pangram API score, colored by the API label. (b) The local model's ranking matches the API. (c) Rate matching removes the decision-boundary offset.}
\label{fig:calibration}
\end{figure}

We use the released Llama-3.2-3B checkpoint of EditLens~\citep{thai2025editlens}, a LoRA adapter with a sequence-classification head. It can be run locally on our full corpora, which would be prohibitively expensive through Pangram's commercial API. To check this local setup, we also scored a sample of $2{,}000$ documents ($1{,}000$ each from Wikipedia and news) with the commercial API, which is not identical to the open-weight release. The local model ranks these documents almost identically to the API (AUC $=0.958$; Figure~\ref{fig:calibration}b), but at its default arg-max decision rule it flags roughly twice as many documents as AI, and so the two differ only in where they place the decision boundary. We hence fit a single-parameter, rate-matched threshold on the API scores, which recovers the API's flag rate exactly ($9.2\%$) and agrees with its labels on $93.9\%$ of documents under five-fold cross-validation (held-out AUC $=0.958$). All EditLens figures in this paper use this threshold.

\subsection{Topics under EditLens}
\label{app:editlens_topics}

\begin{figure}[h]
\centering
\includegraphics[width=\linewidth]{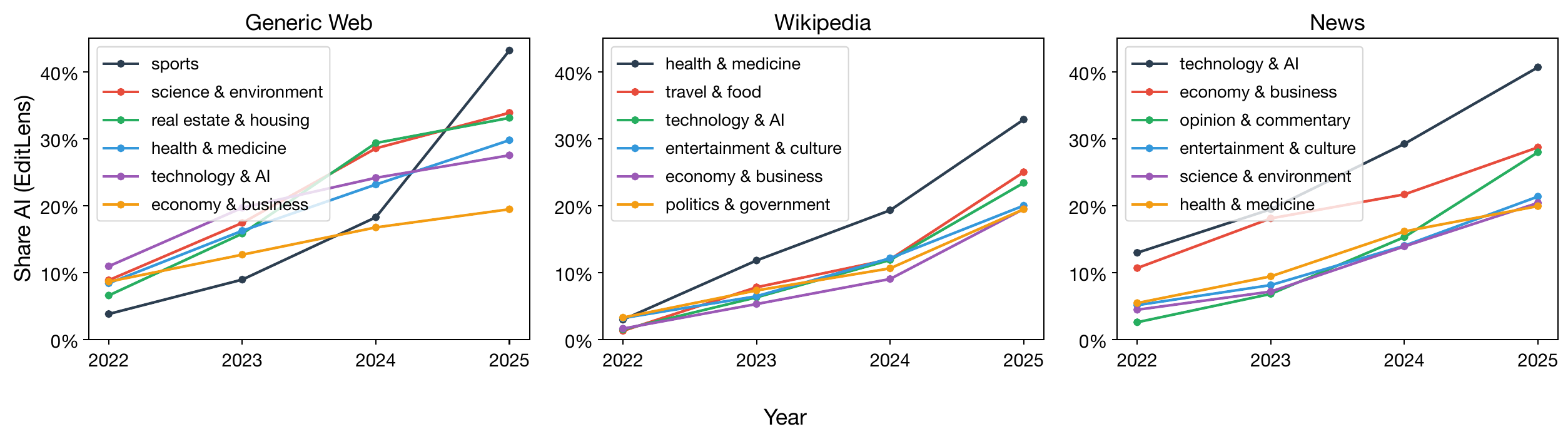}
\caption{\textbf{Topic breakdown under EditLens.} Six highest-scoring topics per corpus in 2025.}
\label{fig:editlens_topics}
\end{figure}

To verify that our topic results are agnostic to the utilized detector, we repeat the topic breakdown with the calibrated EditLens instead of Desklib (Figure~\ref{fig:editlens_topics}). The two analyses, despite utilizing different metrics, agree on the leading topics: \textit{sports} and \textit{science \& environment} on the web, \textit{health \& medicine} and \textit{travel \& food} on Wikipedia, and \textit{technology \& AI} and \textit{economy \& business} in news.

\subsection{Topic Classifier Stability}
\label{app:topic_validation}

Due to the absence of human-annotated ground truth, we cannot report the classifier's overall precision and recall. Instead, we test the robustness of the assignment to the embedding space. To do so, we compute the agreement between our classifier configuration and the identical assignment procedure run with a different encoder (\texttt{all-mpnet-base-v2} instead of \texttt{bge-base-en-v1.5}).

As shown in Table~\ref{tab:topic_validation}, the agreement is $44.5\%$ on the web (Cohen's $\kappa = 0.39$), $50.3\%$ on Wikipedia ($\kappa = 0.45$), and $64.1\%$ on news ($\kappa = 0.60$). Disagreements are generally between neighboring categories, e.g., \textit{economy \& business} and \textit{real estate \& housing}, or \textit{politics \& government} and \textit{war \& conflict}.

We therefore treat the topic breakdown as an exploratory analysis.

\begin{table}[h]
\centering
\small
\input{tab/tbl_topic_validation}
\caption{\textbf{Topic-classifier stability using a different embedding space.}}
\label{tab:topic_validation}
\end{table}

\subsection{Length Comparability Across Corpora}
\label{app:length_match}

The length distributions of the three corpora differ, as they are built from different units (namely, the longest paragraph of a web page, a passage from Wikipedia, and the leading portion of a news article). Because AI detectors are known to be length-sensitive, we repeat the analysis for 2025 on samples restricted to $100$-$400$ words. This range contains $86\%$ of web pages, $62\%$ of Wikipedia passages, and $44\%$ of news articles, and the effect is small, as all differences with respect to the full distributions are within $3$ percentage points. This leads us to conclude that length differences between the corpora do not drive the reported differences.

\begin{table}[h]
\centering
\small
\input{tab/tbl_length_match}
\caption{\textbf{Length-matched comparison.} Restricting all three corpora to $100$-$400$ word samples barely moves the 2025 figures.}
\label{tab:length_match}
\end{table}

\subsection{Passage Weighting on Wikipedia}
\label{app:passage_weighting}

Wikipedia articles are split into passages of up to $500$ words, and each passage is scored as a separate document. Longer articles hence contribute more passages, which would overweight AI-generated articles if they tend to be longer than human-written ones. Table~\ref{tab:passage_weighting} recomputes the 2025 estimate with each article weighted equally (averaging its passages first) and with only each article's first passage. $46.7\%$ of passages exceed Desklib's input length of $256$ tokens and are truncated (median passage length $239$ tokens).

\begin{table}[h]
\centering
\small
\input{tab/tbl_passage_weighting}
\caption{\textbf{Passage weighting on Wikipedia.} Estimated 2025 prevalence $\hat{\pi}$ under three ways of weighting passages, each with its own pre-ChatGPT baseline.}
\label{tab:passage_weighting}
\end{table}

\begin{table}[h]
\centering
\small
\input{tab/tbl_detector_validation}
\caption{\textbf{Detector measurements by period.} Raw Desklib rates and $\hat{\pi}$ are computed on the full corpora; EditLens on a random sample of $1{,}000$ per corpus. Pre-ChatGPT text is assumed to be human-written.}
\label{tab:detector_validation}
\end{table}
\begin{table}[h]
\centering
\small
\input{tab/tbl_html_region}
\caption{\textbf{Page regions, measured two ways.} Attributing a page's score to each of its regions (left) overstates the contrast; scoring each region's own text (right) does not. Rates are over all regions; the main text restricts to regions with at least $100$ words.}
\label{tab:html_region}
\end{table}

\subsection{Sample Sizes per Cell}
\label{app:counts}

We report the number of samples behind Figures~\ref{fig:topic_curated} and~\ref{fig:tld_curated} and their appendix counterparts in Tables~\ref{tab:counts_tld}-\ref{tab:counts_topic_news}.

\begin{table}[h]
\centering
\scriptsize
\input{tab/tbl_counts_tld_year}
\caption{\textbf{Generic web: pages per top-level domain per year} (20 highest-volume TLDs).}
\label{tab:counts_tld}
\end{table}

\begin{table}[h]
\centering
\scriptsize
\input{tab/tbl_counts_topic_web}
\caption{\textbf{Generic web: pages per topic per year.}}
\label{tab:counts_topic_web}
\end{table}

\begin{table}[h]
\centering
\scriptsize
\input{tab/tbl_counts_topic_wiki}
\caption{\textbf{English Wikipedia: passages per topic per year.}}
\label{tab:counts_topic_wiki}
\end{table}

\begin{table}[h]
\centering
\scriptsize
\input{tab/tbl_counts_topic_news}
\caption{\textbf{English news: articles per topic per year.}}
\label{tab:counts_topic_news}
\end{table}

\FloatBarrier
\clearpage
\clearpage

%% file: tab/tbl_topic_fpr.tex
\begin{tabular}{@{}llrrrrr@{}}
\toprule
Corpus & Topic & $n_{\mathrm{pre}}$ & Raw $>0.5$ & Raw $>0.9$ & $\hat{\pi}$ pre & $\hat{\pi}$ 2025 \\
\midrule
Web & technology \& AI & 551 & 44.8\% & 20.1\% & 17.9\% & 40.0\% \\
 & economy \& business & 456 & 40.8\% & 18.9\% & 13.6\% & 30.4\% \\
 & crime \& courts & 10 & 40.0\% & 20.0\% & 7.3\% & 0.0\% \\
 & health \& medicine & 447 & 39.1\% & 19.7\% & 10.2\% & 27.5\% \\
 & sports & 170 & 36.5\% & 12.4\% & 11.5\% & 54.0\% \\
 & science \& environment & 528 & 30.7\% & 11.2\% & 0.0\% & 23.8\% \\
 & real estate \& housing & 255 & 29.8\% & 9.8\% & 0.0\% & 27.2\% \\
 & entertainment \& culture & 172 & 26.7\% & 9.9\% & 0.0\% & 13.2\% \\
 & opinion \& commentary & 297 & 24.6\% & 11.1\% & 0.0\% & 0.0\% \\
 & politics \& government & 261 & 21.1\% & 7.7\% & 0.0\% & 0.0\% \\
 & travel \& food & 332 & 19.9\% & 6.0\% & 0.0\% & 0.0\% \\
 & war \& conflict & 376 & 16.0\% & 5.3\% & 0.0\% & 0.0\% \\
\midrule
Wikipedia & sports & 6,807 & 31.0\% & 10.6\% & 19.0\% & 19.4\% \\
 & science \& environment & 3,139 & 23.6\% & 1.5\% & 9.6\% & 33.2\% \\
 & politics \& government & 3,992 & 18.0\% & 4.9\% & 5.0\% & 16.8\% \\
 & economy \& business & 4,047 & 12.0\% & 2.8\% & 0.0\% & 7.7\% \\
 & real estate \& housing & 2,682 & 11.1\% & 2.5\% & 0.0\% & 4.6\% \\
 & health \& medicine & 870 & 10.1\% & 1.8\% & 0.0\% & 22.9\% \\
 & crime \& courts & 2,342 & 8.5\% & 2.2\% & 0.0\% & 2.9\% \\
 & war \& conflict & 3,541 & 8.2\% & 1.5\% & 0.0\% & 6.2\% \\
 & travel \& food & 926 & 7.7\% & 1.4\% & 0.0\% & 14.9\% \\
 & opinion \& commentary & 5,278 & 7.5\% & 2.2\% & 0.0\% & 4.1\% \\
 & entertainment \& culture & 3,684 & 6.9\% & 1.5\% & 0.0\% & 2.9\% \\
 & technology \& AI & 4,276 & 5.7\% & 1.1\% & 0.0\% & 7.4\% \\
\midrule
News & politics \& government & 6,864 & 54.3\% & 26.5\% & 17.5\% & 20.9\% \\
 & economy \& business & 7,070 & 53.7\% & 28.4\% & 17.5\% & 49.3\% \\
 & crime \& courts & 11,763 & 49.1\% & 22.5\% & 9.7\% & 25.9\% \\
 & technology \& AI & 4,928 & 48.3\% & 23.5\% & 8.2\% & 39.0\% \\
 & health \& medicine & 6,893 & 48.1\% & 22.4\% & 8.1\% & 31.7\% \\
 & travel \& food & 9,080 & 47.9\% & 24.4\% & 8.1\% & 30.3\% \\
 & science \& environment & 9,144 & 45.1\% & 20.1\% & 3.1\% & 29.8\% \\
 & real estate \& housing & 5,754 & 43.0\% & 20.4\% & 0.4\% & 22.8\% \\
 & war \& conflict & 4,149 & 42.3\% & 17.5\% & 0.8\% & 12.7\% \\
 & sports & 18,301 & 39.7\% & 17.0\% & 0.0\% & 2.5\% \\
 & entertainment \& culture & 11,940 & 32.9\% & 12.7\% & 0.0\% & 5.9\% \\
 & opinion \& commentary & 13,053 & 29.2\% & 11.8\% & 0.0\% & 15.0\% \\
\bottomrule
\end{tabular}

%% file: tab/tbl_topic_validation.tex
\begin{tabular}{@{}lrrrr@{}}
\toprule
Corpus & $n$ & Agreement & Cohen's $\kappa$ & ARI \\
\midrule
Web & 12,000 & 44.5\% & 0.390 & 0.201 \\
Wikipedia & 12,000 & 50.3\% & 0.454 & 0.343 \\
News & 12,000 & 64.1\% & 0.604 & 0.501 \\
\bottomrule
\end{tabular}

%% file: tab/tbl_length_match.tex
\begin{tabular}{@{}lrrrrr@{}}
\toprule
Corpus & Median words & \% in 100-400 & 2025 (all) & 2025 (matched) \\
\midrule
Web & 150 & 86\% & 21.1\% & 21.0\% \\
Wikipedia & 177 & 62\% & 11.6\% & 14.2\% \\
News & 443 & 44\% & 22.4\% & 24.2\% \\
\bottomrule
\end{tabular}

%% file: tab/tbl_passage_weighting.tex
\begin{tabular}{@{}lr@{}}
\toprule
Weighting & Desklib \\
\midrule
Per passage (reported) & 11.6\% \\
Per article & 9.3\% \\
First passage only & 9.5\% \\
\bottomrule
\end{tabular}

%% file: tab/tbl_detector_validation.tex
\begin{tabular}{@{}llrrrr@{}}
\toprule
Corpus & Measure & Pre-ChatGPT & 2023 & 2024 & 2025 \\
\midrule
News & Desklib (raw, $>0.5$) & 42.9\% & 43.3\% & 46.8\% & 56.8\% \\
 & Desklib ($\hat{\pi}$) & 0.0\% & 0.7\% & 6.4\% & 22.4\% \\
 & EditLens (raw) & 3.7\% & 5.2\% & 13.3\% & 18.4\% \\
\midrule
Wikipedia & Desklib (raw, $>0.5$) & 14.2\% & 16.4\% & 20.2\% & 24.6\% \\
 & Desklib ($\hat{\pi}$) & 0.0\% & 2.8\% & 6.4\% & 11.6\% \\
 & EditLens (raw) & 0.7\% & 2.5\% & 6.9\% & 23.2\% \\
\bottomrule
\end{tabular}

%% file: tab/tbl_html_region.tex
\begin{tabular}{@{}lrrrr@{}}
\toprule
Region & $n$ & Median words & Page-score attribution & Direct scoring \\
\midrule
\textit{footer} & 20 & 115 & 0.513 & 0.100 \\
\textit{main\_content} & 981 & 138 & 0.412 & 0.060 \\
\textit{comments} & 22 & 129 & 0.113 & 0.045 \\
\textit{header\_or\_nav} & 155 & 150 & 0.483 & 0.045 \\
\textit{sidebar} & 381 & 150 & 0.392 & 0.045 \\
\textit{unknown} & 242 & 249 & 0.364 & 0.029 \\
\bottomrule
\end{tabular}

%% file: tab/tbl_counts_tld_year.tex
\begin{tabular}{@{}lrrrr@{}}
\toprule
TLD & 2022 & 2023 & 2024 & 2025 \\
\midrule
app & 63 & 35 & 74 & 13 \\
ca & 29 & 45 & 206 & 13 \\
co.uk & 57 & 33 & 167 & 45 \\
com & 2,326 & 5,388 & 3,509 & 1,486 \\
com.au & 73 & 97 & 80 & 41 \\
de & 284 & 196 & 153 & 44 \\
eu & 86 & 42 & 69 & 29 \\
in & 35 & 38 & 58 & 14 \\
info & 203 & 66 & 36 & 8 \\
it & 28 & 49 & 45 & 14 \\
net & 119 & 157 & 149 & 59 \\
nl & 59 & 24 & 27 & 3 \\
online & 13 & 19 & 51 & 9 \\
org & 224 & 275 & 273 & 117 \\
pl & 410 & 40 & 52 & 22 \\
pw & 0 & 107 & 22 & 0 \\
ru & 19 & 36 & 65 & 13 \\
shop & 78 & 29 & 34 & 15 \\
site & 9 & 295 & 54 & 4 \\
xyz & 58 & 31 & 14 & 9 \\
\midrule
Total & 4,173 & 7,002 & 5,138 & 1,958 \\
\bottomrule
\end{tabular}

%% file: tab/tbl_counts_topic_web.tex
\begin{tabular}{@{}lrrrr@{}}
\toprule
Topic & 2022 & 2023 & 2024 & 2025 \\
\midrule
crime \& courts & 179 & 7 & 3 & 3 \\
economy \& business & 567 & 1,026 & 860 & 221 \\
entertainment \& culture & 235 & 810 & 401 & 98 \\
health \& medicine & 512 & 665 & 514 & 178 \\
opinion \& commentary & 355 & 730 & 489 & 198 \\
politics \& government & 297 & 478 & 283 & 148 \\
real estate \& housing & 304 & 373 & 477 & 145 \\
science \& environment & 621 & 815 & 893 & 313 \\
sports & 210 & 436 & 345 & 264 \\
technology \& AI & 649 & 1,057 & 737 & 298 \\
travel \& food & 402 & 860 & 551 & 204 \\
war \& conflict & 426 & 619 & 475 & 173 \\
\midrule
Total & 4,757 & 7,876 & 6,028 & 2,243 \\
\bottomrule
\end{tabular}

%% file: tab/tbl_counts_topic_wiki.tex
\begin{tabular}{@{}lrrrr@{}}
\toprule
Topic & 2022 & 2023 & 2024 & 2025 \\
\midrule
crime \& courts & 2,732 & 4,925 & 4,882 & 2,753 \\
economy \& business & 4,783 & 9,532 & 11,185 & 6,178 \\
entertainment \& culture & 4,412 & 8,771 & 9,028 & 5,400 \\
health \& medicine & 1,013 & 1,939 & 1,937 & 1,336 \\
opinion \& commentary & 6,232 & 11,871 & 13,031 & 6,884 \\
politics \& government & 4,970 & 9,674 & 10,728 & 5,796 \\
real estate \& housing & 3,273 & 7,710 & 7,629 & 3,525 \\
science \& environment & 3,699 & 7,352 & 9,369 & 5,055 \\
sports & 7,969 & 14,334 & 15,568 & 8,045 \\
technology \& AI & 5,133 & 9,849 & 10,305 & 5,821 \\
travel \& food & 1,085 & 2,165 & 2,313 & 1,380 \\
war \& conflict & 4,207 & 7,933 & 9,320 & 4,694 \\
\midrule
Total & 49,508 & 96,055 & 105,295 & 56,867 \\
\bottomrule
\end{tabular}

%% file: tab/tbl_counts_topic_news.tex
\begin{tabular}{@{}lrrrr@{}}
\toprule
Topic & 2022 & 2023 & 2024 & 2025 \\
\midrule
crime \& courts & 14,811 & 33,703 & 32,465 & 34,628 \\
economy \& business & 8,952 & 20,067 & 19,781 & 19,734 \\
entertainment \& culture & 14,967 & 33,637 & 34,594 & 19,297 \\
health \& medicine & 8,862 & 16,643 & 15,434 & 11,605 \\
opinion \& commentary & 16,194 & 36,316 & 35,394 & 18,968 \\
politics \& government & 8,240 & 16,721 & 23,609 & 20,917 \\
real estate \& housing & 7,105 & 16,918 & 20,555 & 15,231 \\
science \& environment & 11,615 & 26,328 & 26,507 & 18,339 \\
sports & 23,165 & 49,989 & 54,813 & 34,664 \\
technology \& AI & 6,297 & 14,543 & 15,152 & 10,262 \\
travel \& food & 11,679 & 26,335 & 30,098 & 22,685 \\
war \& conflict & 5,140 & 12,418 & 12,554 & 6,988 \\
\midrule
Total & 137,027 & 303,618 & 320,956 & 233,318 \\
\bottomrule
\end{tabular}

%% file: app/I_estimator.tex
\section{The Prevalence Estimator}
\label{app:estimator}

\subsection{Assumptions}

The estimator in Section~\ref{sec:estimator} rests on three assumptions: (1) $\mu_H$ and $\mu_A$ are stable over the observation window; (2) the pre-ChatGPT period reasonably satisfies $\pi = 0$; and (3) the two components are separable in the mean. Assumption (1) is the weakest, given the ever-changing landscape in LLMs (both raw underlying models and surrounding products).

\subsection{Placebo Test}

We split the pre-ChatGPT window at its median, use the earlier half to estimate $\mu_H$, and then apply the estimator to the later half (Table~\ref{tab:placebo}).

\begin{table}[h]
\centering
\small
\input{tab/tbl_placebo}
\caption{\textbf{Placebo test.} Estimated $\pi$ on held-out pre-ChatGPT text, where the true value is assumed to be zero.}
\label{tab:placebo}
\end{table}

\subsection{Sensitivity to the Baseline Window}

For the baseline window, we use the pre-ChatGPT period, as it can be reasonably assumed to satisfy $\pi = 0$. In Table~\ref{tab:baseline_sens}, we show alternative choices for the baseline window.

\begin{table}[h]
\centering
\small
\input{tab/tbl_baseline_sensitivity}
\caption{\textbf{Baseline-window sensitivity.} Estimated 2025 prevalence under four baseline definitions.}
\label{tab:baseline_sens}
\end{table}

\subsection{Recovery on Mixtures of Known Composition}

To estimate $\mu_A$, we need AI text that is representative of the web distribution, which presumably contains a wide range of configurations, from fully AI-written text to AI-assisted and merely polished text. We therefore construct four conditions from human-written pre-ChatGPT passages: the untouched passage, the same passage lightly edited for clarity, the same passage reworded, and an article written from scratch from its title. We do this using a 3B instruction-tuned model at temperature $0.85$, discarding outputs with bracketed placeholders. We report the resulting $\mu_A$ values in Table~\ref{tab:mu_a}.

For reworded text on Wikipedia, $\mu_A - \mu_H = 0.838 - 0.102 = 0.736$, while assuming $\mu_A = 1$ gives $1 - 0.102 = 0.898$. This makes estimates constructed with that assumption too small by a factor of $1.22$ ($0.898 / 0.736$). When applied to the generic web and news, the same calculation yields $1.02$ and $1.10$, respectively.

\begin{table}[h]
\centering
\small
\input{tab/tbl_mu_a}
\caption{\textbf{Detector response across the AI-involvement spectrum, controlling for subject matter.}}
\label{tab:mu_a}
\end{table}

\begin{figure}[h]
    \centering
    \includegraphics[width=\linewidth]{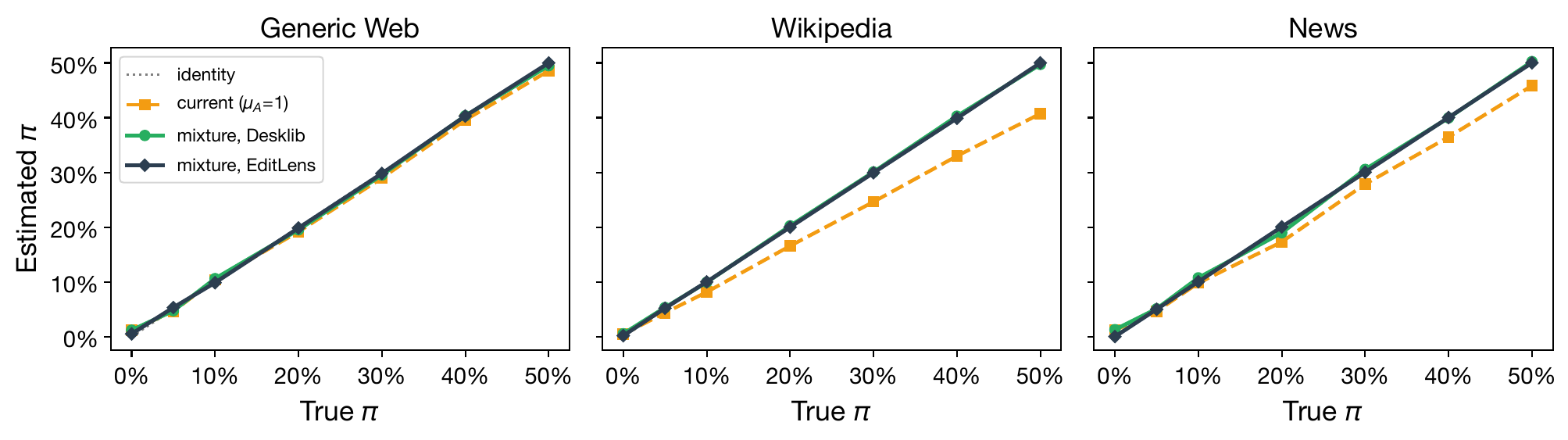}
    \caption{\textbf{Recovery on mixtures of known composition.} AI-rewritten passages mixed into pre-ChatGPT text at controlled $\pi$. The estimator with measured $\mu_A$ (``mixture'') tracks the identity line under both detectors; $\hat{\pi}$, which assumes $\mu_A = 1$ (``conventional''), understates $\pi$, most severely on Wikipedia.}
    \label{fig:synth_recovery}
\end{figure}

In Figure~\ref{fig:synth_recovery}, we report the recovery curves based on mixing the reworded and human conditions at known proportions. With measured $\mu_A$, both detectors recover $\pi$ to within $1.3$ percentage points across the tested range. This analysis is, of course, limited by the simulated nature of the data and by its use of a single model family.

\clearpage

%% file: tab/tbl_placebo.tex
\begin{tabular}{@{}lrrrr@{}}
\toprule
Corpus & $n$ fit & $n$ test & Desklib & EditLens \\
\midrule
Generic Web & 1,949 & 1,906 & 0.57\% & 0.79\% \\
Wikipedia & 20,806 & 20,778 & 0.00\% & 0.49\% \\
News & 13,782 & 13,615 & 0.27\% & 0.00\% \\
\bottomrule
\end{tabular}

%% file: tab/tbl_baseline_sensitivity.tex
\begin{tabular}{@{}lrrrr@{}}
\toprule
Corpus & Oct 2022 only & all pre-ChatGPT & pre-Jun 2023 & pre-Oct 2023 \\
\midrule
Generic Web & 20.0\% & 21.1\% & 21.6\% & 20.2\% \\
Wikipedia & 13.1\% & 11.6\% & 10.8\% & 10.3\% \\
News & 22.7\% & 22.3\% & 22.0\% & 21.9\% \\
\bottomrule
\end{tabular}

%% file: tab/tbl_mu_a.tex
\begin{tabular}{@{}llrrr@{}}
\toprule
Corpus & Condition & $n$ & Desklib mean & EditLens rate \\
\midrule
Generic Web & Human (untouched) & 180 & 0.335 & 0.061 \\
 & AI-polished & 165 & 0.932 & 0.952 \\
 & AI-rewritten & 151 & 0.988 & 1.000 \\
 & Fully generated & 153 & 1.000 & 1.000 \\
\midrule
Wikipedia & Human (untouched) & 180 & 0.102 & 0.011 \\
 & AI-polished & 179 & 0.794 & 0.944 \\
 & AI-rewritten & 171 & 0.838 & 1.000 \\
 & Fully generated & 180 & 1.000 & 1.000 \\
\midrule
News & Human (untouched) & 180 & 0.390 & 0.000 \\
 & AI-polished & 176 & 0.934 & 0.955 \\
 & AI-rewritten & 162 & 0.946 & 0.994 \\
 & Fully generated & 174 & 1.000 & 1.000 \\
\bottomrule
\end{tabular}

%% file: app/J_additional_results.tex
\section{Additional Results}
\label{app:additional_results}

\subsection{Extended TLD Breakdown}
\label{app:full_tld}

Figure~\ref{fig:tld_full} shows the year-over-year estimated prevalence for high-volume TLDs in our corpus.

\noindent\begin{minipage}{\linewidth}
\centering
\includegraphics[width=\linewidth]{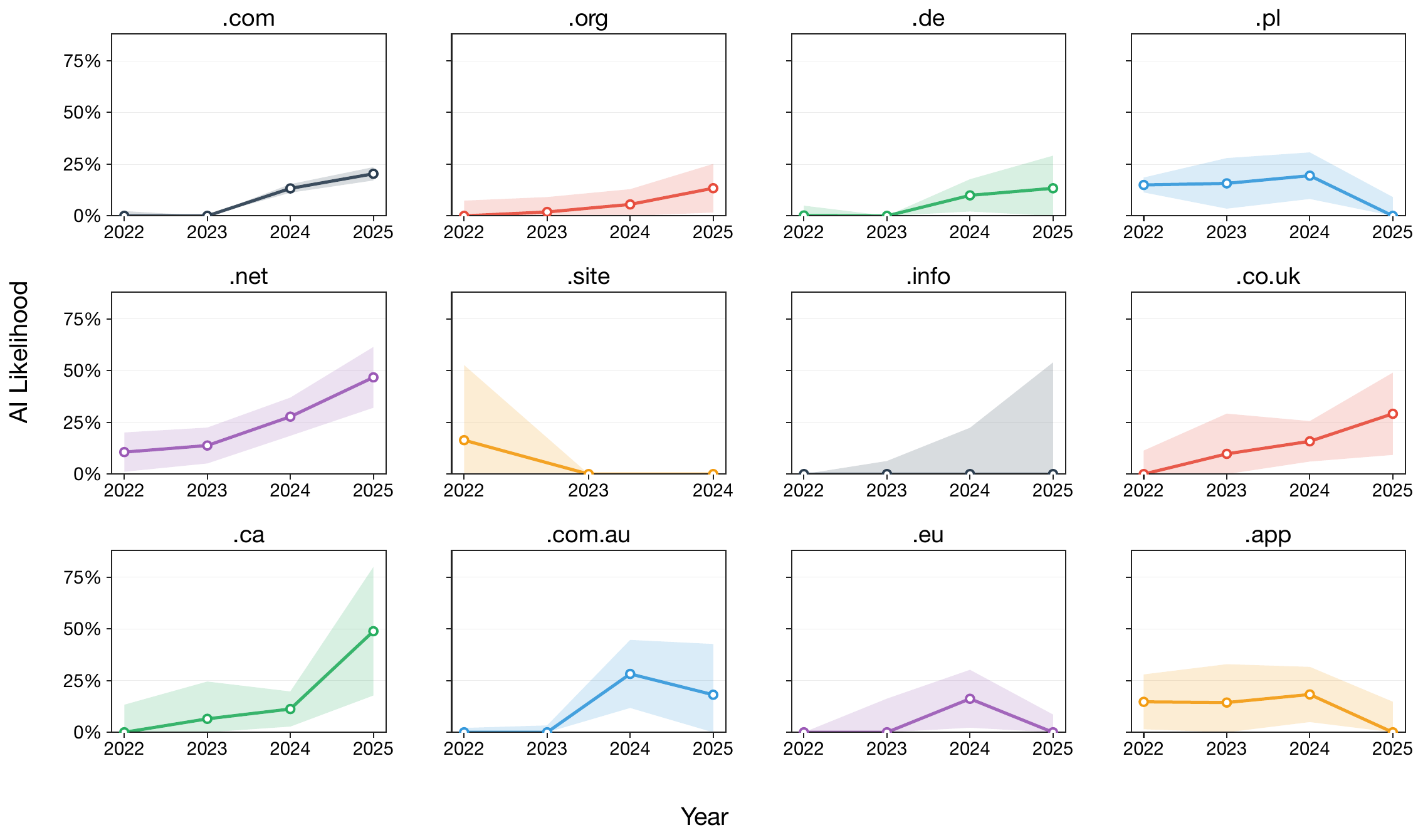}
\captionof{figure}{Extended per-TLD estimated prevalence $\hat{\pi}$, 2022-2025. Pages on non-English TLDs (e.g., \texttt{.de}, \texttt{.pl}) are included only if their text is English.}
\label{fig:tld_full}
\end{minipage}

\clearpage
\subsection{Full Topic Breakdown}
\label{app:full_topic}

Figure~\ref{fig:topic_full} shows the year-over-year estimated prevalence for all $12$ topic categories.

\noindent\begin{minipage}{\linewidth}
\centering
\includegraphics[width=\linewidth]{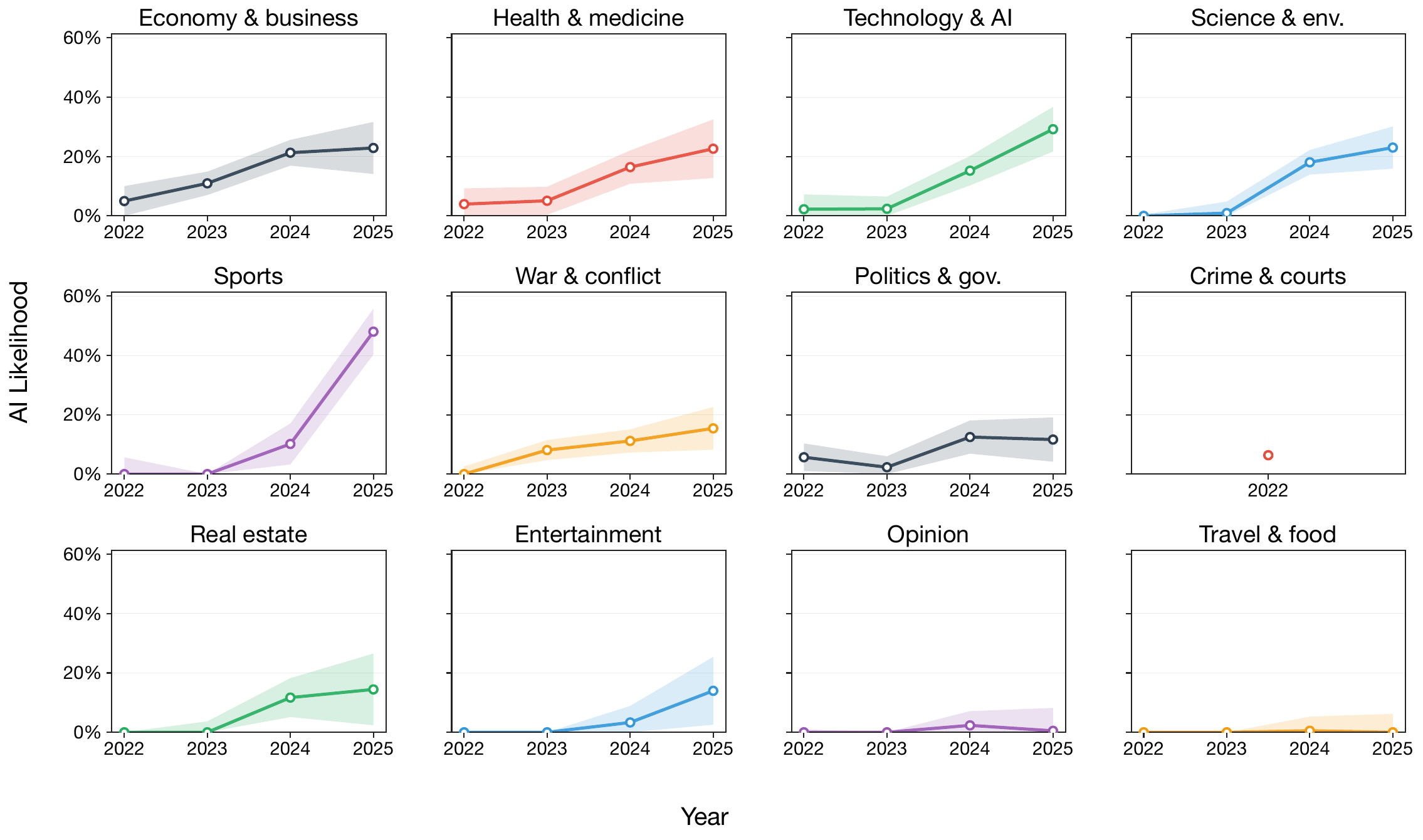}
\captionof{figure}{Extended per-topic estimated prevalence $\hat{\pi}$, 2022-2025.}
\label{fig:topic_full}
\end{minipage}